\documentclass[final,3p]{elsarticle}
\usepackage{amsmath}
\usepackage{amssymb}
\usepackage{graphicx}
\usepackage{tikz}
\usepackage{comment}
\usepackage{tabularx}
\usepackage{booktabs}
\usepackage{array}
\usepackage{float}
\usepackage{algorithm} 
\usepackage{algpseudocode} 
\usepackage{xcolor,graphicx,subfig,lipsum}
\usepackage{enumitem}
\usepackage{multirow}
\usepackage{svg}
\usepackage{hyperref}
\biboptions{sort&compress}
\usepackage{lmodern}
\usepackage{amsmath}
\usepackage{comment}

\begin{document}

\begin{frontmatter}

\title{CROWN: An advanced diffusion-aware deep learning framework for influential nodes identification in complex networks}
\author[inst1]{Mohammed A. Ramadhan\texorpdfstring{\corref{cor1}}{}}
\ead{mohammed.abdullah@staff.uoz.edu.krd}

\author[inst1,inst2]{Abdulhakeem O. Mohammed}
\ead{a.mohammed@uoz.edu.krd}

\author[inst2,inst3]{Shamal AL-Dohuki}
\ead{shamal.taha@auk.edu.krd}

\affiliation[inst1]{organization={Computer Science Department, College of Science, University of Zakho}, 
            addressline={Duhok 42002}, 
            city={Kurdistan Region}, 
            country={Iraq}}
\affiliation[inst2]{organization={Department of Computer Science and Information Technology, The American University of Kurdistan},
            country={Kurdistan Region, Iraq}}

\affiliation[inst3]{
    organization={Department of Computer Science, College of Science, University of Duhok},
    state={Kurdistan Region},
    country={Iraq}}

\cortext[cor1]{Corresponding author}

\begin{abstract}
Identifying influential nodes in complex networks is essential for epidemic control, information spreading, and network management. Although existing learning-based methods achieve promising results, they primarily focus on structural information without sufficiently considering how influence spreads across successive network neighborhoods. To address this limitation, this study proposes CROWN (Competitive diffusion-based Ranking through an Overlap-controlled Wave Network), an advanced diffusion-aware deep learning framework for influential node identification. CROWN introduces two novel structural features, Adaptive Branching Capacity (ABC) and Cross-Scale Diffusion Compensation (CDC), to capture branching diversity and spreading potential across different network scales. Furthermore, a competitive overlap-controlled diffusion mechanism learns potential spreading behavior while reducing repeated node activation. An adaptive multi-wave representation learning mechanism determines the importance of successive diffusion stages, while an adaptive fusion mechanism combines structural and diffusion information for influence prediction. CROWN is trained on synthetic networks generated using the Barabási–Albert model and evaluated against nine methods across 15 real-world networks with diverse topological characteristics. Experimental results demonstrate that CROWN achieves the highest average Kendall’s Tau of 0.7955 and the highest average Jaccard Similarity of 0.7386, with average relative improvements of 6.29\% and 6.66\%, respectively, over the second-best-performing deep learning model. CROWN achieves a Monotonicity Index of 1.0 across all evaluated networks. Ablation experiments confirm the effectiveness of the proposed components, while computational efficiency analyses indicate that CROWN maintains competitive training and testing times. The findings demonstrate that integrating structural and diffusion-aware learning improves ranking accuracy and generalization capability across diverse network topologies while maintaining low computational costs.
\end{abstract}

\begin{keyword}
Complex networks, Influential node identification, Deep learning, Diffusion-aware learning, Influence ranking.
\end{keyword}
\end{frontmatter}

\section{Introduction}\label{sec:Introduction}

Complex networks provide an effective representation of interconnected systems in various real-world domains, where nodes represent individual entities and edges describe the relationships or interactions between them. Within these networks, nodes exhibit different levels of importance depending on their structural positions and their ability to influence other nodes. Certain nodes can initiate large-scale spreading processes, whereas others may have limited influence despite having similar local connectivity. Accurately identifying these influential nodes is essential in numerous applications, including epidemic prevention \cite{Epdmic-control-ye2023vital}, viral marketing \cite{marketing-2009discovering}, information spreading in social networks \cite{Social1-2011small, social2-2021golden, social3-2018top, socialnetwork-ishfaq2022identifying}, and network management \cite{networkManagment-wang2024influential}. However, estimating the spreading influence of individual nodes remains a challenging task because diffusion behavior is determined not only by immediate connections but also by complex interactions across successive network neighborhoods.

Various centrality-based methods have been developed to estimate node influence by examining different structural properties of networks. For instance, Degree Centrality (DC) \cite{DCfreeman-FREEMAN1978215} evaluates the number of direct connections, Betweenness Centrality (BC) \cite{BC-freeman1977set} measures the importance of nodes along shortest paths, and Eigenvector Centrality (EC) \cite{EC2007} considers the importance of neighboring nodes. Other approaches, such as PageRank (PR) \cite{pagerank1998}, K-core (KC) \cite{k-shell2010identification}, K-shell Iteration Factor (KSIF) \cite{KSIF2016fast}, and Layered Clustering Degree (LCD) \cite{LCD-mohammed2026lcd}, evaluate node importance through iterative ranking and structural decomposition, respectively. Although these methods provide valuable information about network topology, their effectiveness largely depends on the structural properties considered in their formulations. Methods relying on local information may overlook spreading opportunities beyond immediate neighborhoods, whereas those incorporating global information often require more extensive computations. Furthermore, their predefined formulations may limit their adaptability to different network structures and complex diffusion behaviors.

Recent advances in Machine Learning (ML) and Deep Learning (DL) have introduced alternative approaches to influential node identification. ML-based methods generally estimate node influence by learning relationships between manually constructed structural features and spreading influence scores \cite{ls-svm-wen2018lsvm, zhao2020-7machine, ML-and-Centralityhajarathaiah2024node, ramadhan2026machine}. These methods offer greater flexibility than conventional centrality measures by combining multiple topological characteristics within a learning framework. However, their effectiveness largely depends on the quality and representational capability of the extracted features. Meanwhile, DL-based approaches employ architectures such as Convolutional Neural Networks (CNNs) and Graph Neural Networks (GNNs) to learn complex structural representations from network data \cite{Anew-approach-zhang2022new, infGCN-zhao2020, yu2020rcnn, ou2022iM-RCNN, expert-chu2026expert, ramadhan2026lightweight}. In particular, GNNs provide an effective mechanism for integrating node characteristics with neighborhood information, allowing structural dependencies to be captured through successive aggregation operations.

Despite the promising performance of existing learning-based approaches, learning structural information alone may not fully capture how information spreads throughout a network. For example, two nodes with similar degrees and neighborhood characteristics may have different spreading capabilities depending on their branching opportunities and the ability of their neighbors to continue the spreading process. Moreover, multiple spreading paths may reach the same nodes, particularly in densely connected regions, causing some spreading contributions to be counted more than once. Different stages of diffusion may also have different effects on the overall spreading influence of a node. These observations highlight the importance of considering branching diversity, propagation overlap, and multi-scale diffusion behavior within the learning process. However, capturing these properties while maintaining low computational costs remains an important challenge.

Another important challenge arises from the structural diversity of real-world networks. Networks vary in size, connectivity patterns, degree distributions, density, and neighborhood organization. These differences can affect both spreading behavior and the generalization capability of learning-based models. A model trained on a particular network structure may not achieve the same level of accuracy when applied to networks with different topological characteristics. Therefore, an effective influential node identification framework should learn diffusion-related information that can be applied across diverse network structures while maintaining computational efficiency. Accordingly, this study addresses the following research question: How can diffusion-aware representation learning improve the accuracy and generalization capability of influential node identification across diverse network topologies? To address this question, this study proposes CROWN, an advanced diffusion-aware deep learning framework designed to improve influential node identification while maintaining computational efficiency. The framework introduces two structural features, ABC and CDC, to capture branching opportunities and the relationships between different propagation scales. These features extend conventional local structural features by considering higher order network information without explicitly constructing multi-hop neighborhoods. A competitive overlap-controlled diffusion mechanism is introduced to learn potential spreading behavior through adaptive activation and transmission factors while reducing repeated node activation. Furthermore, an adaptive multi-wave representation mechanism learns the importance of different diffusion stages, while a structural-diffusion fusion mechanism combines structural and diffusion information into a unified node representation.

Unlike approaches that require complex subgraph construction or dense matrix representations \cite{yu2020rcnn, ou2022iM-RCNN, expert-chu2026expert, Anew-approach-zhang2022new, ramadhan2026hybrid}, CROWN performs structural learning and adaptive diffusion directly over network connections. Although the proposed framework incorporates several advanced learning mechanisms, it maintains a lightweight architecture and competitive computational efficiency. This design aims to achieve higher ranking accuracy without significantly increasing computational costs. Moreover, training on a synthetic network and testing on real-world networks with different structural characteristics allows the generalization capability of the proposed framework to be investigated. The effectiveness of CROWN is evaluated across 15 real-world networks under different experimental conditions.
The main contributions of this study are summarized as follows:

\begin{itemize}

\item Two novel structural features, ABC and CDC, are introduced to characterize branching diversity and spreading capabilities across successive network scales. ABC captures the capacity and distribution of branching opportunities, while CDC captures the relationship between successive propagation scales. Together, these features provide higher order structural information without explicitly constructing neighborhoods across multiple hops.

\item A competitive diffusion mechanism with adaptive overlap control is developed to learn potential spreading behavior through learnable initial activation, adaptive edge transmission, and competitive exposure estimation. The mechanism dynamically balances two exposure formulations and controls repeated node activation, enabling the model to capture complex diffusion behavior across successive propagation waves.

\item An adaptive wave representation learning mechanism is proposed to determine the relative importance of different diffusion stages according to individual node characteristics. Furthermore, an adaptive fusion mechanism integrates structural representations with learned diffusion information, enabling the framework to capture different aspects of node influence within a unified representation.

\item Extensive experiments conducted across 15 real-world networks demonstrate the effectiveness, generalization capability, and computational efficiency of CROWN. The proposed framework achieves an average Kendall’s Tau of 0.7955 and an average jaccard similarity of 0.7386, with average relative improvements of 6.29\% and 6.66\%, respectively, over the second-best-performing deep learning model. Furthermore, CROWN achieves an monotonicity index score of 1.0 across all evaluated networks while maintaining competitive computational efficiency.

\end{itemize} 

The remainder of this paper is organized as follows. Section \ref{sec:relatedworks} reviews related work on influential node identification. Section \ref{sec:Method} describes the proposed CROWN framework, including feature construction and model architecture. Section \ref{sec:Experimental Setup} presents the experimental setup, while Section \ref{sec:results} discusses the experimental results. Finally, Section \ref{sec:conclusion} concludes the paper. 
The source code and experimental network datasets used in this study will be made publicly available upon acceptance of the manuscript in the GitHub repository: \href{https://github.com/mohammed-ar96/CROWN-Model}{CROWN-Model}.

\section{Related work} \label{sec:relatedworks}
Identifying influential nodes in complex networks has received considerable attention, leading to the development of various methods that differ in how node influence is estimated. Existing methods can be broadly categorized into three main groups: centrality-based, ML-based, and DL-based methods.

Centrality-based methods estimate node influence by considering different structural properties of networks. Conventional measures, such as DC \cite{DCfreeman-FREEMAN1978215}, BC \cite{BC-freeman1977set}, EC \cite{EC2007}, and Closeness Centrality (CC) \cite{CC1966centrality}, evaluate node importance from different topological perspectives. Other methods, such as KC \cite{k-shell2010identification}, Mixed Degree Decomposition (MDD) \cite{MDD-zeng2013ranking}, and H-Index (HI) \cite{H-index2016h}, consider additional structural information to improve the identification of influential nodes. Although these methods provide useful information about network topology, their predefined mathematical formulations may limit their ability to capture complex spreading behavior. Moreover, their performance may vary across networks with different structural characteristics.

To address these limitations, ML-based approaches have been introduced to learn the relationships between structural features and node spreading influence. Wen et al. \cite{ls-svm-wen2018lsvm} employed a least squares support vector machine to estimate node importance in complex networks. Zhao et al. \cite{zhao2020-7machine} and Hajarathaiah et al. \cite{ML-and-Centralityhajarathaiah2024node} investigated the use of multiple centrality measures within ML-based frameworks for influential node identification. Rezaei et al. \cite{rezaei2023machine} considered influential node identification as a regression problem by constructing feature vectors containing different structural characteristics, including node degree, connectivity, and extended coreness. In our previous work \cite{ramadhan2026machine}, an ML-based approach was developed by combining structural features with a Random Forest Regressor to estimate node spreading influence. Although these approaches provide greater flexibility than conventional centrality-based methods, their effectiveness largely depends on the selected input features, which may not fully capture complex relationships across different network neighborhoods.

Recent advances in DL have introduced new approaches for learning structural information from complex networks. Yu et al. \cite{yu2020rcnn} proposed RCNN, which constructs matrix representations of node-centered subgraphs and employs a CNN to estimate node spreading influence. Ou et al. \cite{ou2022iM-RCNN} extended this approach by introducing MRCNN, which combines multiple structural characteristics, including V-community, neighborhood degree, and K-core, within a multi-channel input representation. Zhang et al. \cite{Anew-approach-zhang2022new} developed CGNN, a hybrid model that combines CNN and GNN components to learn different aspects of network structure. Although these approaches demonstrate promising ranking performance, the construction and processing of individual subgraph representations may require considerable computation time, particularly in large-scale networks.
GNN-based approaches provide an alternative by learning node representations directly from network connections. Zhao et al. \cite{infGCN-zhao2020} introduced InfGCN, which employs graph convolutional networks to identify influential nodes. More recently, Chu et al. \cite{expert-chu2026expert} proposed EDGIN, an expert-driven graph isomorphism network for identifying key nodes in complex networks. In our previous work \cite{ramadhan2026lightweight}, 1D-CGS was introduced as a lightweight deep learning model that integrates a one-dimensional CNN with GraphSAGE to capture local structural features and neighborhood information. Although 1D-CGS achieves competitive ranking accuracy while maintaining low computational costs, its architecture primarily focuses on structural representation learning rather than explicitly modeling diffusion behavior across successive propagation stages.

Despite the promising performance of existing learning-based approaches, capturing structural characteristics alone may not fully explain the spreading influence of individual nodes. Nodes with similar local characteristics may exhibit different spreading capabilities due to differences in branching opportunities, overlapping spreading contributions, and neighborhood structures. These limitations highlight the need to consider both structural information and potential diffusion behavior within a unified learning framework. Accordingly, CROWN is introduced to address these limitations by integrating diffusion-aware structural features with adaptive diffusion learning while maintaining computational efficiency.

\section{Method} \label{sec:Method}
\begin{figure}[H] 
    \centering
    \includegraphics[width=\textwidth]{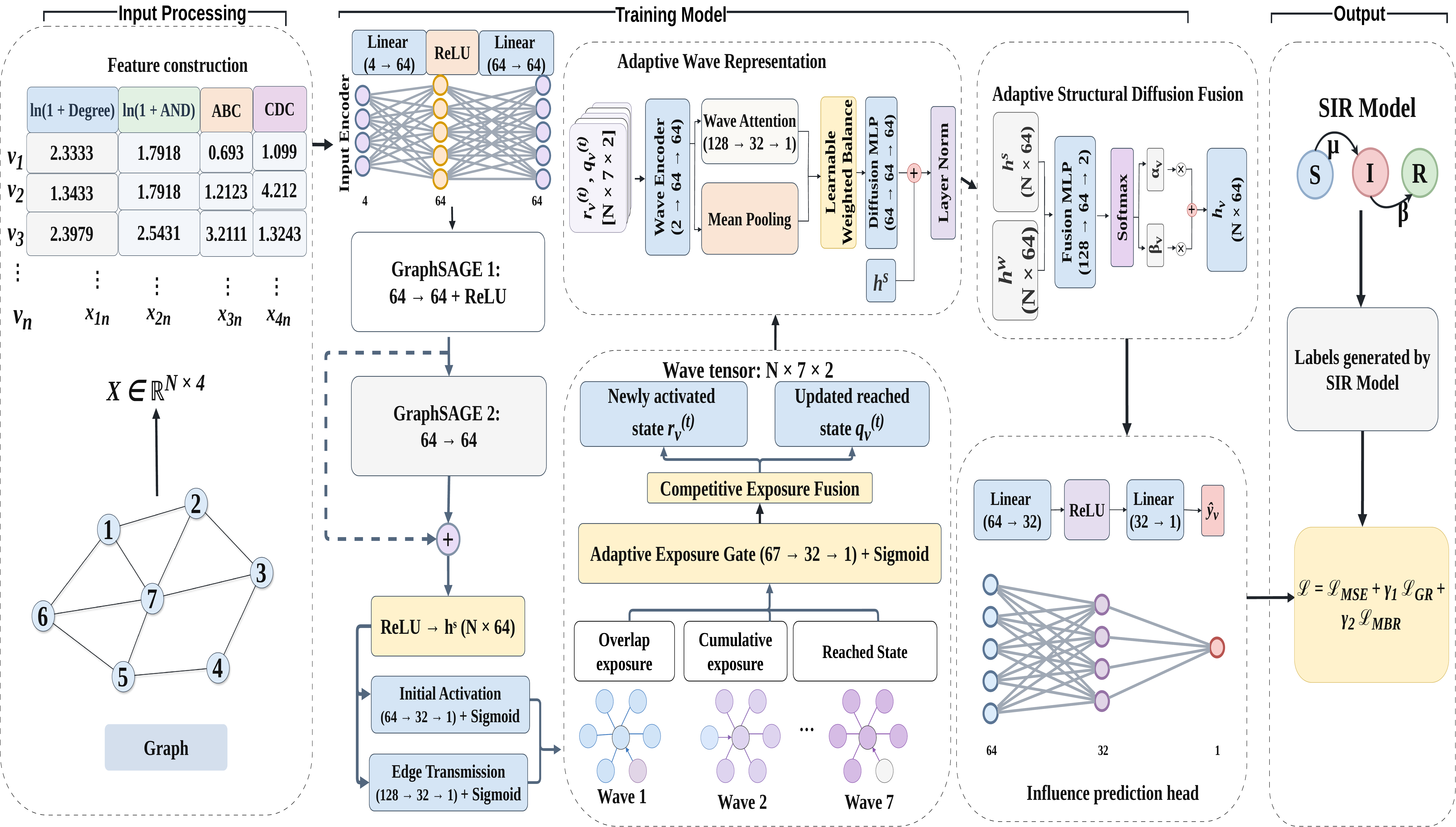} 
    \caption{CROWN integrates structural learning and adaptive diffusion to estimate node influence. Four topological features are encoded through fully connected and GraphSAGE layers. The resulting representations guide competitive overlap-controlled diffusion across seven successive waves. Adaptive wave representation and structural-diffusion fusion combine the learned information, which is subsequently mapped to a scalar influence score through fully connected layers.}
    \label{img1:methodology}
\end{figure}

This section presents the architecture and implementation of the proposed CROWN model. First, we introduce a feature construction mechanism that combines local topological information with two proposed structural features, ABC and CDC. Next, we describe the process of generating node influence labels using the Susceptible–Infected–Recovered (SIR) model \cite{SIR2001epidemic}. We then present the architecture of CROWN, including structural representation learning, learnable initial activation and edge transmission, competitive overlap-controlled diffusion, adaptive wave representation, and structural-diffusion fusion. Finally, we describe the training objective designed to improve both influence prediction and node ranking performance. An overview of the proposed model architecture is provided in Fig. \ref{img1:methodology}.

\subsection{Feature Construction} \label{sec:feature constructio}
To represent each node in the network, we construct a feature vector composed of four topological features that capture both local connectivity and multi-step spreading potential. While node degree and average neighbor degree provide basic information about the node and its immediate neighbors, we introduce two additional features, ABC and CDC, to characterize the distribution of branching opportunities and the interactions between successive propagation scales. These features are designed to capture diffusion-related structural information without explicitly extracting multi-hop neighborhoods, thereby maintaining low computational complexity.
Let \(G=(V,E)\) be an undirected, unweighted graph, where \(V\) is the set of nodes with \(|V|=n\), and \(E\) is the set of edges with \(|E|=m\). For each node \(v_i\in V\), the following features are extracted:

\textbf{Node degree.} The degree of a node represents the number of its immediate neighbors and provides a basic indication of its direct spreading capability. It is defined as:

\begin{equation}
\deg(v_i)=|N(v_i)|
\label{eq:degree}
\end{equation}
where \(N(v_i)\) denotes the set of nodes directly connected to \(v_i\).

\textbf{Average Neighbor Degree (AND).} This feature represents the average degree of the immediate neighbors of a node. It provides information about the connectivity strength of its neighborhood and is computed as:

\begin{equation}
\mathrm{AND}(v_i)=
\begin{cases}
\displaystyle\frac{1}{\deg(v_i)}
\sum_{v_j\in N(v_i)}\deg(v_j),
& \deg(v_i)>0,\\
0, & \deg(v_i)=0.
\end{cases}
\end{equation}

Unlike node degree, which considers only the number of direct connections, AND considers the connectivity of neighboring nodes and their potential to sustain further spreading.

\textbf{Adaptive Branching Capacity (ABC).} Although node degree and AND provide useful local structural information, they do not explicitly characterize how potential spreading opportunities are distributed among neighboring branches. A node may have a large branching capacity that is concentrated in a single neighbor, while another node with the same branching capacity may have more evenly distributed spreading opportunities. To capture this difference, we introduce ABC.
For each neighbor \(v_j\in N(v_i)\), the second-order branching capacity through \(v_j\) is defined as:
\begin{equation}
b_{ij}=\deg(v_j)-1
\end{equation}
where \(b_{ij}\) denotes the number of potential outward connections through neighbor \(v_j\), excluding the immediate backward connection to node \(v_i\). The total second-order branching capacity of node \(v_i\) is then computed as:
\begin{equation}
B_i=\sum_{v_j\in N(v_i)}b_{ij}
\label{equation 4}
\end{equation}
where \(B_i\) represents the total number of two-step non-backtracking walks originating from node \(v_i\).
Although \(B_i\) represents the total number of branching opportunities, it does not describe how these opportunities are distributed among individual neighbors. To capture this distribution, a branching concentration factor is defined as follows:
\begin{equation}
H_i=
\frac{
\displaystyle\sum_{v_j\in N(v_i)}b_{ij}^{2}
}{
B_i^{2}+\epsilon
}
\end{equation}
where \(H_i\) denotes the branching concentration factor of node \(v_i\), and \(\epsilon\) is a small positive constant used to prevent division by zero. For nodes with nonzero branching capacity, a higher value of \(H_i\) indicates that spreading opportunities are concentrated among fewer neighboring branches, while a lower value indicates a more balanced distribution. Based on the total branching capacity and the concentration factor, ABC is formulated as:
\begin{equation}
\mathrm{ABC}(v_i)=
\ln(1+B_i)(1-\lambda H_i)
\end{equation}
where \(\lambda\in[0,1]\) controls the contribution of the concentration factor. This formulation preserves the overall branching capacity while reducing the contribution of highly concentrated branching patterns.

\textbf{Cross-scale Diffusion Compensation (CDC).} While ABC captures the number and distribution of second-order branching opportunities, it does not consider the ability of individual branches to support further spreading. To address this limitation, CDC is introduced to capture the relationship between second-order and third-order branching within each neighboring branch. For each neighbor \(v_j\in N(v_i)\), the non-backtracking expansion capacity is defined as:
\begin{equation}
e_{ij}=
\sum_{v_k\in N(v_j)\setminus\{v_i\}}
\left(\deg(v_k)-1\right)
\label{eqation 7}
\end{equation}
where \(e_{ij}\) represents the number of three-step non-backtracking walks originating from node \(v_i\) through neighbor \(v_j\), \(v_k\) denotes a neighbor of \(v_j\) other than \(v_i\), and \(\deg(v_k)-1\) represents the remaining branching opportunities of node \(v_k\) after excluding the immediate backward connection to \(v_j\). Equivalently, using the previously computed branching capacity, Eq. (\ref{eqation 7}) can be expressed as:
\begin{equation*}
e_{ij}=B_j-\left(\deg(v_i)-1\right)
\end{equation*}

where \(B_j\) denotes the total second-order branching capacity of neighbor \(v_j\), computed using Eq. \ref{equation 4}. This equivalent formulation avoids explicitly traversing the multi-hop neighborhood of each node. To characterize the interaction between successive propagation scales, we define a cross-scale branching coefficient as:
\begin{equation}
s_{ij}=
\sqrt{(1+b_{ij})(1+e_{ij})}-1
\end{equation}
where \(s_{ij}\) denotes the cross-scale branching coefficient associated with neighbor \(v_j\), while \(b_{ij}\) and \(e_{ij}\) represent its second-order branching and third-order expansion capacities, respectively. The geometric interaction captures the joint contribution of these two propagation scales within the same branch. Adding one to both quantities prevents the interaction from becoming zero when one of the branching capacities is zero, while subtracting one ensures that the coefficient remains zero when both capacities are zero. The total cross-scale branching capacity of node \(v_i\) is subsequently computed as:
\begin{equation}
S_i=\sum_{v_j\in N(v_i)}s_{ij}
\end{equation}
where \(S_i\) represents the aggregated cross-scale branching capacity across all immediate neighbors of node \(v_i\).
Similar to ABC, the distribution of cross-scale branching opportunities is characterized using a concentration factor defined as:
\begin{equation}
Q_i=
\frac{
\displaystyle\sum_{v_j\in N(v_i)}s_{ij}^{2}
}{
S_i^{2}+\epsilon
}
\end{equation}
where \(Q_i\) denotes the cross-scale concentration factor of node \(v_i\). For nodes with nonzero cross-scale branching capacity, a higher value of \(Q_i\) indicates greater dependence on a limited number of branches, whereas a lower value indicates a more distributed cross-scale expansion capacity. Finally, CDC is formulated as:
\begin{equation}
\mathrm{CDC}(v_i)=
\ln(1+S_i)(1-\lambda Q_i)
\end{equation}
where \(S_i\) represents the total cross-scale branching capacity, \(Q_i\) denotes its concentration factor, and \(\lambda\) controls the contribution of the concentration adjustment. Unlike approaches that aggregate non-backtracking walk counts independently at different propagation depths, CDC combines successive branching capacities within each neighboring branch before aggregation. Consequently, it can distinguish structural configurations with identical aggregate branching counts but different relationships between successive propagation scales.
In the proposed feature construction mechanism, \(\lambda\) and \(\epsilon\) are set to \(0.5\) and \(10^{-8}\), respectively. Each node is represented by a four-dimensional feature vector defined as:
\begin{equation}
x_i=\left[
\ln(1+\deg(v_i)),\,
\ln(1+AND(v_i)),\,
ABC(v_i),\,
CDC(v_i)
\right]
\end{equation}

where \(x_i\in\mathbb{R}^{4}\) denotes the feature vector of node \(v_i\), and \(\mathbb{R}\) represents the set of real numbers.The logarithmic transformations applied to node degree and AND reduce the differences in numerical scale between the extracted features.
The feature vectors of all nodes are organized into a feature matrix \(X\in\mathbb{R}^{n\times4}\), which serves as input to the proposed CROWN model.
Although ABC and CDC incorporate higher-order structural information, their computation relies on shared branching quantities and a fixed number of edge-wise aggregation operations. Therefore, the complete feature construction mechanism requires an overall time complexity of \(O(n+m)\), without explicitly enumerating multi-hop walks, constructing subgraphs, or performing diffusion simulations. This enables the proposed model to incorporate multi-scale structural information while maintaining computational efficiency.
\subsection{Ground Truth Influence Estimation} \label{sec:generating labels}
The proposed CROWN model is developed within a supervised learning framework in which the task of identifying influential nodes is formulated as a regression problem. Accordingly, each node requires a numerical label that reflects its spreading influence within the network. To obtain these labels, we employ the SIR model \cite{SIR2001epidemic} to simulate the diffusion process originating from each node.

In the SIR model, each node can occupy one of three states: susceptible (S), infected (I), or recovered (R). Initially, a single node \(v_i\) is selected as the infection source, while all remaining nodes are in the susceptible state. During each simulation step, infected nodes transmit the infection to their susceptible neighbors with an infection probability \(\mu\) and transition to the recovered state with a recovery probability \(\beta\). The recovery probability \(\beta\) is set to 1. Recovered nodes can no longer participate in the infection process. The simulation terminates when no infected nodes remain in the network.

Since the SIR model is stochastic, a single simulation may not provide a reliable estimation of node influence. Therefore, the diffusion process is independently repeated 1000 times for each node, and its spreading influence is calculated as the average number of nodes infected throughout these simulations. The ground-truth influence label of node \(v_i\) is defined as:
\begin{equation}
y_i=\frac{1}{R}\sum_{r=1}^{R}I_i^{(r)}
\end{equation}

where \(y_i\) denotes the ground-truth influence score of node \(v_i\), \(R\) represents the total number of independent SIR simulations, \(r\) denotes the simulation index, and \(I_i^{(r)}\) represents the total number of nodes infected during the \(r\)-th simulation initiated from node \(v_i\).

The infection probability is determined relative to the epidemic threshold, which is computed as:
\begin{equation}
\mu_{c}=
\frac{\langle k\rangle}
{\langle k^2\rangle-\langle k\rangle}
\end{equation}

where \(\mu_{c}\) denotes the estimated epidemic threshold, \(\langle k\rangle\) represents the average node degree, and \(\langle k^2\rangle\) denotes the average squared node degree of the network.

For label generation during training, the infection probability is set to \(\mu=1.5\mu_{c}\), allowing diffusion to operate above the estimated epidemic threshold. The resulting influence scores are organized into a label vector:
\begin{equation}
Y=[y_1,y_2,\ldots,y_n]
\end{equation}

where \(Y\in\mathbb{R}^{n\times1}\) represents the ground-truth influence labels of all nodes. These labels are used to guide CROWN in learning the relationship between the extracted structural features and the actual spreading influence estimated by the SIR model.

\subsection{CROWN Architecture} \label{sec:model}
The proposed CROWN model is designed to capture both structural characteristics and potential spreading behavior through a unified deep learning architecture. Unlike conventional graph-based learning approaches that primarily rely on neighborhood aggregation, CROWN incorporates an adaptive diffusion mechanism that models successive propagation waves, controls overlapping spreading contributions, and learns the relative importance of different diffusion stages. The model consists of three main stages: an input layer, hidden layers responsible for structural and diffusion representation learning, and an output layer for predicting node influence scores.

\textbf{Input layer.} The model receives a feature matrix \(X\in\mathbb{R}^{n\times4}\), where each row \(x_i\) contains the four features of node \(v_i\), as described in Section \ref{sec:feature constructio}. Network connectivity is represented using a bidirectional edge index, in which each undirected edge is represented by two directed connections. This representation enables efficient neighborhood aggregation and diffusion propagation without constructing a dense adjacency matrix.

\textbf{Structural representation learning.} The input features are initially processed through two fully connected layers with dimensions \(4\rightarrow64\rightarrow64\), with a ReLU activation function applied after the first layer. The resulting embeddings are subsequently processed through two GraphSAGE \cite{GraphSage2017inductive} layers, each with a hidden dimension of 64. The first GraphSAGE layer is followed by a ReLU activation function, while the second incorporates a residual connection from the output of the first layer before applying ReLU. The resulting structural representation is denoted by \(h_i^s\in\mathbb{R}^{H}\), where \(H=64\) represents the hidden dimension. This mechanism integrates individual node characteristics with neighborhood information while preserving previously learned structural representations through the residual connection.

\textbf{Learnable initial activation and edge transmission.} Rather than assigning fixed activation and transmission probabilities, CROWN learns these quantities from the structural representations of nodes. The initial activation of each node is obtained by processing its structural representation through a multilayer perceptron (MLP) with dimensions \(64\rightarrow32\rightarrow1\), followed by a sigmoid activation function. The initial activation and reached states are defined as:
\begin{equation}
r_i^{(0)} = q_i^{(0)} =
\sigma\left(\mathrm{MLP}_{a}(h_i^s)\right)
\end{equation}
where \(r_i^{(0)}\) denotes the initial activation state of node \(v_i\), \(q_i^{(0)}\) represents its initial reached state, and \(\sigma(\cdot)\) denotes the sigmoid activation function. Both states are initialized with the same learned value and serve as the starting point for the adaptive diffusion process.
Similarly, the transmission factor associated with each directed connection is learned from the concatenated structural representations of its source and destination nodes. The concatenated representation is processed through an MLP with dimensions \(128\rightarrow32\rightarrow1\), followed by a sigmoid activation function. The resulting transmission factor is denoted by \(p_{ji}\in(0,1)\), representing the learned transmission strength from node \(v_j\) to node \(v_i\). A ReLU activation function is applied after the first fully connected layer in both MLPs.
These learned quantities allow the diffusion mechanism to adapt to different structural configurations instead of relying on uniform propagation parameters. They represent latent diffusion-related quantities rather than actual SIR infection probabilities.

\textbf{Competitive overlap-controlled diffusion.} During diffusion, a node may receive spreading contributions from multiple neighboring nodes simultaneously. Direct aggregation of these contributions may lead to an excessive estimation of spreading potential, particularly in densely connected regions. To address this issue, CROWN introduces a competitive diffusion mechanism that combines overlap controlled exposure with cumulative exposure.
At propagation wave \(t\), the incoming spreading contribution from neighbor \(v_j\) to node \(v_i\) is determined by multiplying the learned transmission factor \(p_{ji}\) by the activation state of neighbor \(v_j\) at the previous wave, denoted by \(r_j^{(t-1)}\). The overlap-controlled exposure is formulated as:
\begin{equation}
o_i^{(t)}
=
1-
\prod_{v_j\in N(v_i)}
\left(1-p_{ji}r_j^{(t-1)}\right)
\end{equation}
where \(o_i^{(t)}\) represents the overlap-controlled exposure of node \(v_i\) at propagation wave \(t\), and \(N(v_i)\) denotes its immediate neighborhood. The multiplicative formulation accounts for multiple incoming spreading contributions while maintaining the resulting exposure within a bounded interval.
To capture the combined strength of incoming spreading contributions, cumulative exposure is additionally computed as:
\begin{equation}
u_i^{(t)}
=
1-\exp\left(
-\sum_{v_j\in N(v_i)}
p_{ji}r_j^{(t-1)}
\right)
\end{equation}

where \(u_i^{(t)}\) denotes the cumulative exposure of node \(v_i\) at wave \(t\), and \(\exp(\cdot)\) represents the exponential function. This formulation transforms the accumulated incoming contributions into a bounded exposure value, reducing the effect of excessively large incoming influence.
Since the importance of these two exposure mechanisms may vary across nodes and propagation waves, an adaptive exposure gate is introduced. The structural representation \(h_i^s\), overlap-controlled exposure \(o_i^{(t)}\), cumulative exposure \(u_i^{(t)}\), and previous reached state \(q_i^{(t-1)}\) are concatenated to form a 67-dimensional representation. This representation is processed through an MLP with dimensions \(67\rightarrow32\rightarrow1\), with ReLU and sigmoid activation functions applied after the first and second layers, respectively.
The resulting competitive exposure is expressed as:
\begin{equation}
e_i^{(t)}
=
(1-\eta_i^{(t)})o_i^{(t)}
+
\eta_i^{(t)}u_i^{(t)}
\end{equation}

where \(e_i^{(t)}\) denotes the competitive exposure of node \(v_i\) at wave \(t\), and \(\eta_i^{(t)}\in(0,1)\) represents the learnable exposure gate. This mechanism adaptively balances the two exposure formulations according to the structural characteristics and evolving diffusion state of each node.

To control repeated activation, the competitive exposure is adjusted according to the previously reached state. The newly activated state and updated reached state are computed as:
\begin{equation}
\begin{aligned}
r_i^{(t)}
&=
(1-q_i^{(t-1)})e_i^{(t)},\\
q_i^{(t)}
&=
\min\left(1,q_i^{(t-1)}+r_i^{(t)}\right).
\end{aligned}
\end{equation}

where \(r_i^{(t)}\) denotes the newly activated state of node \(v_i\) at wave \(t\), and \(q_i^{(t)}\) represents its cumulative reached state. The term \(1-q_i^{(t-1)}\) reduces the contribution of subsequent exposures as the reached state increases, while the minimum operation ensures that the cumulative reached state does not exceed one.

The diffusion process is performed across seven successive waves. At each wave, the newly activated and updated reached states are retained to characterize the evolving spreading behavior of each node. The resulting diffusion states of all nodes are organized into a wave tensor of dimensions \(n\times7\times2\).

\textbf{Adaptive wave representation.} Different propagation waves may provide different levels of information regarding node influence. Early waves primarily capture local spreading behavior, whereas subsequent waves incorporate information from more extended propagation stages. Therefore, assigning equal importance to all waves may limit the representation capability of the model.
To address this limitation, the two diffusion states of each wave are processed through a wave encoder consisting of two fully connected layers with dimensions \(2\rightarrow64\rightarrow64\), with a ReLU activation function applied after the first layer. The encoded representation of node \(v_i\) at wave \(t\) is denoted by \(z_i^{(t)}\in\mathbb{R}^{H}\).

A node-dependent attention mechanism is subsequently employed to determine the relative importance of individual diffusion waves. For each wave, the structural representation and corresponding wave embedding are concatenated and processed through an MLP with dimensions \(128\rightarrow32\rightarrow1\). A ReLU activation function is applied after the first layer, followed by a softmax operation across all waves to obtain normalized attention weights.
To preserve both adaptively selected and general diffusion information, the attention-based wave representation is combined with a mean-pooled representation through a learnable weighted balance:
\begin{equation}
\bar{h}_i^w
=
(1-\rho)
\sum_{t=1}^{L}\omega_i^{(t)}z_i^{(t)}
+
\frac{\rho}{L}
\sum_{t=1}^{L}z_i^{(t)}
\end{equation}

where \(\bar{h}_i^w\in\mathbb{R}^{H}\) represents the balanced wave representation of node \(v_i\), \(L=7\) denotes the total number of diffusion waves, \(\omega_i^{(t)}\) represents the normalized attention weight assigned to wave \(t\), and \(\rho\in(0,1)\) denotes a learnable balancing coefficient obtained through a sigmoid transformation of a trainable scalar parameter.
The balanced wave representation is subsequently processed through a diffusion MLP with dimensions \(64\rightarrow64\rightarrow64\), with a ReLU activation function applied after the first layer. The resulting representation is combined with the structural representation through a residual connection and processed using layer normalization. The enhanced diffusion representation is denoted by \(h_i^w\in\mathbb{R}^{H}\).
This mechanism enables the model to emphasize informative propagation waves while preserving general diffusion information across all waves.

\textbf{Adaptive structural-diffusion fusion.} The structural representation captures individual node characteristics and neighborhood information, while the enhanced diffusion representation incorporates learned spreading behavior across successive propagation waves. Since the relative importance of these representations may differ among nodes, CROWN employs an adaptive fusion mechanism.

The structural and diffusion representations are concatenated and processed through an MLP with dimensions \(128\rightarrow64\rightarrow2\), with a ReLU activation function applied after the first layer. A softmax activation function is then employed to generate two normalized fusion weights. The final node representation is obtained as:
\begin{equation}
h_i^f
=
\alpha_i h_i^s+\beta_i h_i^w
\end{equation}

where \(h_i^f\in\mathbb{R}^{H}\) denotes the fused representation of node \(v_i\), and \(\alpha_i\) and \(\beta_i\) represent the adaptive weights assigned to the structural and diffusion representations, respectively, satisfying \(\alpha_i+\beta_i=1\).
This mechanism allows the model to determine the relative contribution of structural and diffusion information according to the characteristics of each node rather than assigning fixed importance to either representation.

\textbf{Output layer.} The fused node representation is processed through two fully connected layers with dimensions \(64\rightarrow32\rightarrow1\). A ReLU activation function is applied after the first layer, while the second maps the resulting representation to a scalar influence score \(\hat{y}_i\). Finally, the nodes are ranked according to their predicted influence scores.
The proposed architecture combines lightweight structural encoding, overlap-controlled adaptive diffusion, and multi-scale diffusion learning within a unified framework. Its design reduces redundant computations during edge transmission learning and avoids explicit multi-hop neighborhood construction, enabling efficient influence prediction in large-scale networks.

\textbf{Training objective.} The proposed CROWN model is trained using a combined loss function that considers both influence prediction accuracy and node ranking performance. While Mean Squared Error (MSE) minimizes the difference between predicted and ground-truth influence scores, it does not directly consider the relative ranking of nodes. To address this limitation, two additional loss components are incorporated: Global Ranking Loss (GR) and Multi-Boundary Ranking Loss (MBR).

The MSE loss is defined as:
\[
\mathcal{L}_{\mathrm{MSE}}=
\frac{1}{n}\sum_{i=1}^{n}
(\hat{y}_i-y_i)^2
\]

where \(y_i\) and \(\hat{y}_i\) denote the ground-truth and predicted influence scores of node \(v_i\), respectively.
The global ranking loss aims to preserve the relative ordering of nodes according to their spreading influence. At each training epoch, \(\min(2048,2n)\) node pairs are randomly sampled, and their predicted rankings are compared with the corresponding ground-truth rankings. The loss is computed as:
\[
\mathcal{L}_{\mathrm{GR}}=
\frac{1}{|\mathcal{P}|}
\sum_{(i,j)\in\mathcal{P}}
\ln\left(
1+\exp\left[-s_{ij}(\hat{y}_i-\hat{y}_j)\right]
\right)
\]

where \(\mathcal{P}\) represents the set of valid sampled node pairs, and \(s_{ij}=\operatorname{sign}(y_i-y_j)\) indicates their relative ground-truth ordering.
While the global ranking loss considers node pairs across the entire network, the multi-boundary ranking loss focuses on identifying highly influential nodes at different ranking boundaries. Specifically, ranking boundaries ranging from 10 to 300 with a step size of 10 are considered, provided that each boundary is smaller than the total number of nodes. For each boundary, 64 node pairs are randomly sampled from up to 20 nodes immediately inside and outside the corresponding top-\(k\) ranking boundary. The loss is defined as:
\[
\mathcal{L}_{\mathrm{MBR}}=
\frac{1}{|\mathcal{B}|}
\sum_{(i,j)\in\mathcal{B}}
\ln\left(1+\exp(\hat{y}_j-\hat{y}_i)\right)
\]

where \(\mathcal{B}\) represents the collection of valid sampled boundary pairs, with node \(v_i\) located inside the corresponding ranking boundary and node \(v_j\) located outside it. This mechanism encourages highly influential nodes to receive higher predicted scores than nodes located below the corresponding ranking boundaries.
For both ranking losses, node pairs with ground-truth score differences not exceeding \(10^{-8}\) are excluded. If no valid pairs are available, the corresponding ranking loss is set to zero. Finally, the overall training objective is formulated as:
\[
\mathcal{L}=
\mathcal{L}_{\mathrm{MSE}}
+\gamma_1\mathcal{L}_{\mathrm{GR}}
+\gamma_2\mathcal{L}_{\mathrm{MBR}}
\]

where \(\gamma_1\) and \(\gamma_2\) control the contributions of the global and multi-boundary ranking losses, respectively, and are set to 0.2 and 0.1. By combining these three loss components, CROWN learns to estimate node spreading influence, preserve the overall node ranking, and improve the identification of highly influential nodes.

\section{Experimental Setup} \label{sec:Experimental Setup}

\subsection{Network Datasets} 
The experimental evaluation of CROWN is conducted using both synthetic and real-world networks. Synthetic networks with different sizes and average degrees are considered to determine a suitable training configuration, while 15 real-world networks from various domains are employed to evaluate the model's effectiveness and generalization capability. The datasets used in this study are described below.

\textbf{Training networks.} To examine the effect of network size and connectivity on CROWN, synthetic networks are generated using the Barabási–Albert (BA) model \cite{barabasi1999emergence} with different network sizes [1000, 2000, 3000, 4000, 8000] nodes and average degrees \(\langle k\rangle \in \{4, 10, 20\}\). Experimental results indicate that CROWN achieves the most stable performance when trained on a network with 1000 nodes and an average degree of 4. Accordingly, this network is selected for model training in the subsequent experiments.

\textbf{Testing networks.} The real-world networks used in the experiments include Email-U \cite{email-guimera2003self}, Elegans \cite{elegans-duch2005community}, Email-D \cite{net-web}, EPA \cite{net-web}, Erdos \cite{net-web}, Figeys \cite{figeys-2007large}, Hamster \cite{hamster-kunegis2013konect}, Oz \cite{oz-freeman1998exploring}, PowerG \cite{power-watts1998collective}, Router \cite{router-spring2004measuring}, Sex \cite{Sex-2011simulated}, CiteSeer \cite{citeseer-eliassi2008collective}, Twitter \cite{twitter-leskovec2012learning}, FilmT \cite{filmt-guo2016novel}, and Vidal \cite{vidal-rual2005towards}. The main topological properties of these networks are summarized in Table \ref{table:topology}.

\newcolumntype{C}{>{\centering\arraybackslash}X}
\begin{table}[H] 
\centering
\resizebox{\textwidth}{!}{%
\fontsize{8pt}{9pt}\selectfont
\begin{tabularx}{\textwidth}{lCCCCCC}
\toprule
\textbf{Networks}	& \textbf{Nodes}	& \textbf{Edges} & \textbf{Density}& \textbf{${\langle k \rangle}$} & \textbf{$k_{max}$} & 
 \textbf{$\mu_c$}\\
\midrule
Oz & 217 & 1839 & 0.0785 & 16.949 & 56 & 0.0513 \\
Elegans & 453 & 2040 & 0.0199 & 9.007 & 239 & 0.0254 \\
FilmT & 874 & 1309 & 0.0034 & 2.995 & 67 & 0.1116 \\
Email-U	& 1133	& 5451  & 0.0085 & 9.622 & 71 & 0.0565  \\
Email-D & 1891 & 4465 & 0.0025 & 4.722 & 404 & 0.0138 \\
Figeys & 2239 & 6432  & 0.0026 & 5.745 & 314 & 0.0182 \\
Hamster	& 2426 & 16631  & 0.0057 & 13.711 & 273 & 0.0241 \\
Vidal & 3133 & 6726 & 0.0014 & 4.294 & 129 & 0.0698 \\
Citeseer & 3264 & 4536 & 0.0009 & 2.779 & 99 & 0.1688 \\
EPA		& 4271	& 8909  & 0.0010 & 4.172 & 175 & 0.0367\\
PowerG & 4941 & 6594 & 0.0005 & 2.669 & 19 & 0.3483 \\
Router	& 5022	& 6258  & 0.0005 & 2.492   & 106 & 0.0786 \\
Erdos & 6927 & 11850 & 0.0005 & 3.421 & 507 & 0.0236 \\
Sex & 10106	 & 39016 & 0.0008 & 7.721 & 311 & 0.0315 \\
Twitter & 23370	 & 32831 & 0.0001 & 2.81 & 238 & 0.0267 \\
\bottomrule
\end{tabularx}
}
\caption{Topological characteristics of the 15 real-world networks.}
\label{table:topology}
\end{table}

\subsection{Implementation Details}
The proposed CROWN framework is implemented using PyTorch and PyTorch Geometric. Each node is represented by a four-dimensional feature vector containing node degree, AND, ABC, and CDC. The hidden representation dimension is set to 64, and the number of diffusion waves is fixed at seven. For the proposed feature construction mechanism, the concentration adjustment parameter \(\lambda\) is set to 0.5.

CROWN is trained for 500 epochs using the Adam optimizer \cite{AdamOp-2014adam} with a learning rate of 0.001. The training labels are obtained by performing 1000 independent SIR simulations for each node, with the infection probability set to \(\mu=1.5\mu_c\). After training, the learned model parameters are kept fixed, and the model is directly applied to the 15 real-world networks without additional training or fine-tuning. This experimental setting allows the generalization capability of CROWN to be evaluated across networks with different sizes and topological characteristics.
To ensure consistent evaluation, the same model configuration is maintained across all testing networks. Model performance is assessed in terms of ranking accuracy, identification of highly influential nodes, ranking discriminability, and computational efficiency.
All experiments are conducted on a computer equipped with an Intel processor and 8 GB of RAM running Windows. The proposed framework is implemented using Python 3.8.3, PyTorch 2.4.1, and PyTorch Geometric 2.6.1. All training and testing experiments are performed on the CPU without GPU acceleration.

\subsection{Evaluation Criteria} \label{sec:eval-metric}
The performance of CROWN is evaluated from three complementary perspectives: overall ranking accuracy, identification of highly influential nodes, and ranking discriminability. For this purpose, three evaluation metrics are employed: Kendall’s Tau (\(\tau\)), Jaccard Similarity (JS), and Monotonicity Index (MI). Together, these metrics provide a comprehensive assessment of the quality of the predicted rankings.

\textbf{Kendall’s Tau (\(\tau\)).} Kendall’s Tau \cite{kendall1938new} measures the agreement between the predicted node ranking and the ground-truth ranking obtained through SIR simulations. It evaluates the relative ordering of node pairs based on the numbers of concordant and discordant pairs. A pair is considered concordant when its relative order is consistent in both rankings and discordant when its order is reversed. Kendall’s Tau is defined as:
\[
\tau=\frac{C-D}{\frac{1}{2}n(n-1)},
\]
where \(C\) and \(D\) represent the numbers of concordant and discordant pairs, respectively, and \(n\) denotes the total number of ranked nodes. The value of \(\tau\) ranges from \(-1\) to \(1\), where higher values indicate stronger agreement between the predicted and ground-truth rankings.

\textbf{Jaccard Similarity (JS).} While Kendall’s Tau evaluates agreement across the entire ranking, Jaccard Similarity \cite{Jacc-1998jaccard} focuses specifically on the identification of highly influential nodes. Let \(P_k\) and \(S_k\) denote the sets of the top-\(k\) nodes obtained from the predicted and ground-truth rankings, respectively. JS is calculated as:
\[
JS(k)=\frac{|P_k\cap S_k|}{|P_k\cup S_k|}.
\]

The resulting value ranges from 0 to 1, where a higher value indicates a greater overlap between the predicted and ground-truth sets of influential nodes.

\textbf{Monotonicity Index (MI).} The Monotonicity Index \cite{MR-bae2014identifying} evaluates the ability of a ranking method to distinguish nodes by assigning different influence scores. A ranking containing many nodes with identical scores provides limited information about their relative importance. MI is defined as:
\[
MI=\left(1-
\frac{\displaystyle\sum_{r\in\mathcal{R}}n_r(n_r-1)}
{n(n-1)}
\right)^2,
\]

where \(\mathcal{R}\) denotes the set of distinct ranks, \(n_r\) represents the number of nodes assigned to rank \(r\), and \(n\) is the total number of ranked nodes. The MI value ranges from 0 to 1, with values closer to 1 indicating fewer tied ranks and greater ranking discriminability.

The combined use of these metrics allows CROWN to be evaluated not only in terms of overall ranking agreement but also in its ability to identify the most influential nodes and distinguish their individual spreading capabilities.

\subsection{Comparative Methods} 
To evaluate the effectiveness of CROWN, nine existing influential node identification methods are selected for comparison, including six centrality-based approaches and three deep learning-based models. These methods consider different aspects of network topology and employ various strategies to estimate the spreading influence of individual nodes.
Centrality-based methods. DC \cite{DCfreeman-FREEMAN1978215} estimates node influence based on the number of immediate connections, whereas BC \cite{BC-freeman1977set} considers the role of a node in connecting other nodes through shortest paths. The HI \cite{H-index2016h} evaluates node importance by considering both the number and degree of neighboring nodes. KC \cite{k-shell2010identification} determines node importance according to its structural position within the network cores. MDD \cite{MDD-zeng2013ranking} combines original and residual node degrees during an iterative decomposition process, while neighborhood degree (ND) \cite{ND-namtirtha2021best} estimates spreading potential by aggregating the degrees of immediate neighbors.
Deep learning-based methods. RCNN \cite{yu2020rcnn} employs a convolutional neural network to learn structural patterns from matrix representations of node-centered subgraphs. MRCNN \cite{ou2022iM-RCNN} extends this approach by incorporating multiple channels containing different topological properties to enrich the learned representations. In contrast, 1D-CGS \cite{ramadhan2026lightweight} combines a one-dimensional convolutional neural network with GraphSAGE to capture local feature patterns and neighborhood information within a lightweight architecture.

The selected methods provide a comprehensive basis for examining the effectiveness of CROWN against both conventional topology-based measures and existing learning-based approaches. All methods are evaluated on the same testing networks using consistent ground-truth influence scores and evaluation criteria.

\begin{figure}[H]
    \centering
    \begin{tikzpicture}
        \node (img1) at (0, 0) {\includegraphics[width=0.95 \textwidth]{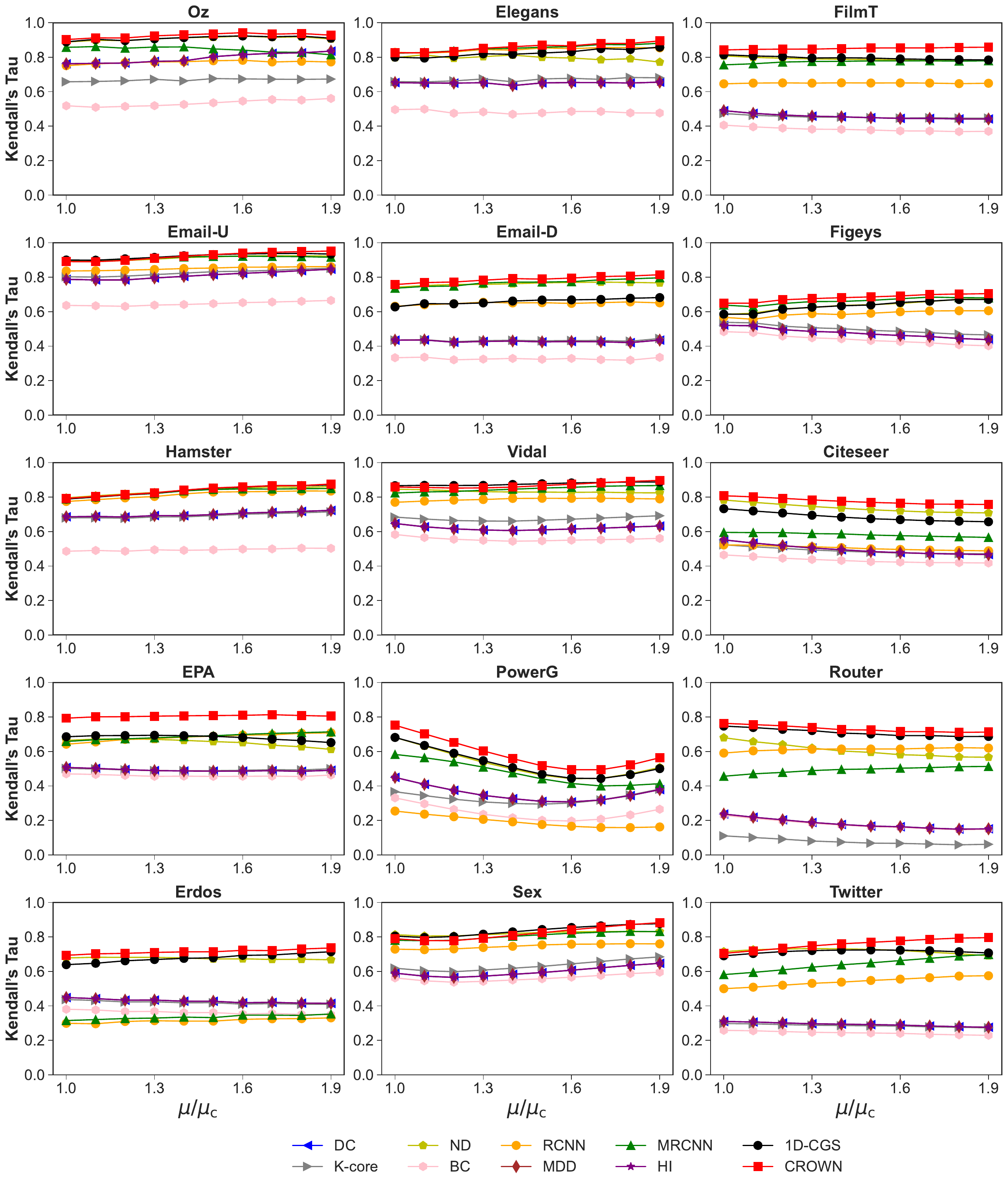}};
    \end{tikzpicture}
    \caption{Ranking accuracy under varying infection rates.}
\label{img:kendall}
\end{figure}

\section{Results and Discussion}\label{sec:results}
This section presents a comprehensive evaluation of CROWN model across 15 real-world networks with diverse topological characteristics. The experimental analysis focuses on the effectiveness of diffusion-aware representation learning in improving overall ranking accuracy, identifying highly influential nodes, and distinguishing individual spreading capabilities while maintaining computational efficiency. The performance of CROWN is compared with six centrality-based methods and three existing deep learning models under different experimental conditions. Furthermore, an ablation study is conducted to examine the contribution of individual components within the proposed framework, while a parameter sensitivity analysis investigates the effect of the number of diffusion waves on ranking performance.
\newcolumntype{P}{>{\centering\arraybackslash}X}
\begin{table}[H] 
\centering
\resizebox{\textwidth}{!}{%
\fontsize{6.5pt}{8pt}\selectfont
\begin{tabularx}{\textwidth}{lllllllllllll}
\toprule
\textbf{Net.} & \textbf{BC} & \textbf{DC} & \textbf{HI} & \textbf{KC} & \textbf{MDD} & \textbf{ND} & \textbf{MRCNN} & \textbf{RCNN} & \textbf{\mbox{1D-CGS}} & \textbf{CROWN} & \textbf{\(\Delta\tau\)} & \textbf{\(I_{\mathrm{rel}}\)}\\
\midrule

Oz & 0.5335 & 0.7950 & 0.7863 & 0.6683 & 0.8561 & 0.9085 & 0.8453 & 0.7712 & 0.9106 & \textbf{0.9259} & \(+1.53\) & \(+1.68\)\\

Elegans & 0.4823 & 0.6503 & 0.6619 & 0.6696 & 0.6612 & 0.7966 & 0.8536 & 0.8439 & 0.8248 & 0.8590 & \(+3.42\) & \(+4.15\)\\

FilmT & 0.3815 & 0.4564 & 0.4558 & 0.4536 & 0.4845 & 0.7891 & 0.7735 & 0.6495 & 0.7962 & \textbf{0.8510} & \(+5.48\) & \(+6.88\)\\

Email-U& 0.6460 & 0.8106 & 0.8393  & 0.8252 & 0.8048 & 0.9110 & 0.9123 & 0.8500 & 0.9219 & \textbf{0.9223} & \(+0.04\) & \(+0.04\)\\

Email-D & 0.3268 & 0.4280 & 0.4333 & 0.4330& 0.4267 & 0.7615 & 0.7686 & 0.6482 & 0.6597 & \textbf{0.7880} & \(+12.83\) & \(+19.45\)\\



Figeys  &  0.4397 & 0.4767  & 0.4989 & 0.4984 &  0.5387 & 0.6342 & 0.6617 & 0.5876 & 0.6337 & \textbf{0.6806} & \(+4.69\) & \(+7.40\)\\

Hamster	& 0.4945 & 0.7001 & 0.6962 & 0.6929 & 0.7140 & 0.8366 & 0.8297 & 0.8141 & 0.8379 & \textbf{0.8399} & \(+0.20\) & \(+0.24\)\\

Vidal  & 0.5563 & 0.6208 & 0.6734 & 0.6736 & 0.5446 & 0.8323 & 0.8477 & 0.7868 & \textbf{0.8764} & 0.8692 & \(-0.72\) & \(-0.82\)\\

Citeseer 	& 0.4341 & 0.4973 & 0.4924 & 0.4889 & 0.4952 & 0.7371 & 0.5822 & 0.5044 & 0.6863 & \textbf{0.7771} & \(+9.08\) & \(+13.23\)\\


EPA	& 0.4598 & 0.4918 & 0.4953 & 0.4939 & 0.4785 & 0.6531 & \textbf{0.6884} & 0.6822 &  0.6812 & \textbf{0.8056} & \(+12.44\) & \(+18.26\)\\

PowerG	& 0.2444 & 0.3566 & 0.3476 & 0.3283 & 0.3766 & 0.5260 & 0.4745 & 0.1932 & 0.5284 & \textbf{0.5861} & \(+5.77\) & \(+10.92\)\\

Router	& 0.1770 & 0.1810  & 0.0779  & 0.0776 & 0.3251 & 0.6090 & 0.4924 & 0.6123 & 0.7104 & \textbf{0.7314} & \(+2.10\) & \(+2.96\)\\

Erdos & 0.3623 & 0.4282 & 0.4197 & 0.4195 & 0.4209 & 0.6757 & 0.3349 & 0.3146 & 0.6782 & \textbf{0.7149} & \(+3.67\) & \(+5.41\)\\




Sex & 0.5623 & 0.5989 & 0.6333 & 0.6338 & 0.6072 & 0.8208 & 0.8063 & 0.7464 & \textbf{0.8364} & 0.8227 & \(-1.37\) & \(-1.64\)\\

Twitter & 0.2436 & 0.2926 & 0.2856 & 0.2855 & 0.2952 & 0.7191 & 0.6426 & 0.5413 & 0.7146 & \textbf{0.7590} & \(+4.44\) & \(+6.21\)\\

\bottomrule
\end{tabularx}
}
\caption{Average Kendall’s Tau values of CROWN and competing methods across 15 real-world networks. The columns \(\Delta\tau\) and \(I_{\mathrm{rel}}\) represent the absolute difference multiplied by 100 and the relative improvement (\%) of CROWN over 1D-CGS, respectively.}
\label{table:kendall}
\end{table}
\textbf{Robustness under varying infection rates} 
The effectiveness of CROWN in estimating the spreading influence of individual nodes is evaluated using Kendall’s Tau. To assess ranking accuracy under different spreading conditions, the predicted node rankings are compared with the ground-truth rankings obtained from SIR simulations at infection rates ranging from \(1.0\mu_{\mathrm{c}}\) to \(1.9\mu_{\mathrm{c}}\). Fig. \ref{img:kendall} illustrates the ranking performance of different methods under these infection rates, while Table \ref{table:kendall}.  summarizes the corresponding average Kendall’s Tau values.
The experimental results demonstrate that CROWN achieves the highest average ranking accuracy in 13 out of the 15 real-world networks, with an overall average Kendall’s Tau of 0.7955. Among the competing methods, 1D-CGS achieves the second-highest overall average of 0.7531, followed by ND, MRCNN, and RCNN, with average values of 0.7473, 0.7009, and 0.6363, respectively. Compared with 1D-CGS, the strongest competing deep learning model, CROWN achieves an absolute improvement of 4.24, corresponding to a relative improvement of 6.291\%.
Considerable improvements over 1D-CGS are observed in Email-D, EPA, Citeseer, and PowerG. Specifically, CROWN increases Kendall’s Tau from 0.6597 to 0.7880 in Email-D and from 0.6812 to 0.8056 in EPA, achieving relative improvements of 19.45\% and 18.26\%, respectively. Similarly, in Citeseer and PowerG, CROWN achieves Kendall’s Tau values of 0.7771 and 0.5861, compared with 0.6863 and 0.5284 obtained by 1D-CGS, representing improvements of 13.23\% and 10.92\%, respectively. Additional improvements are observed in Figeys, FilmT, Twitter, Erdos, and Elegans, with relative improvements of 7.40\%, 6.88\%, 6.21\%, 5.41\%, and 4.15\%, respectively.
Although CROWN outperforms 1D-CGS in 13 out of the 15 real-world networks, slightly lower ranking accuracy is observed in Vidal and Sex, with relative reductions of 0.82\% and 1.64\%, respectively. Nevertheless, CROWN maintains competitive performance in both networks.
As shown in Fig. \ref{img:kendall}, CROWN achieves consistently high ranking accuracy across different infection rates in most of the evaluated networks. Although the performance of the competing methods varies with changes in the infection rate, CROWN generally maintains superior ranking accuracy. This demonstrates the robustness of the proposed framework under different spreading conditions and its ability to adapt to diverse network topologies.

\newcolumntype{D}{>{\centering\arraybackslash}X}
\begin{table}[H] 
\centering
\resizebox{\textwidth}{!}{%
\fontsize{6.5pt}{8pt}\selectfont
\begin{tabularx}{\textwidth}{lllllllllllll}
\toprule
\textbf{Net.}&\textbf{BC}&\textbf{DC}&\textbf{HI}&\textbf{KC}&\textbf{MDD}&\textbf{ND}&\textbf{MRCNN}&\textbf{RCNN}&\textbf{\mbox{1D-CGS}}&\textbf{CROWN}&\textbf{\(\Delta_{JS}\)}&\textbf{\(I_{\mathrm{rel}}\)}\\   
\midrule

Oz & 0.7375 & 0.8636 & 0.8433 & 0.7732 & 0.9001 & 0.9330 & 0.8698 & 0.8462 & 0.9342 & \textbf{0.9415} & \(+0.73\) & \(+0.78\)\\

Elegans & 0.5501 & 0.7149 & 0.7033 & 0.7028 & 0.7344 & 0.7909 & 0.8332 & 0.8060 & 0.8302 & \textbf{0.8596} & \(+2.94\) & \(+3.54\)\\

FilmT & 0.3304 & 0.5152 & 0.5805 & 0.5708 & 0.5425 & 0.7436 & 0.8057 & 0.7230 & \textbf{0.8189} & 0.8122 & \(-0.67\) & \(-0.82\)\\

Email-U & 0.4883 & 0.7129 & 0.7140 & 0.5774 & 0.7509 & 0.8641 & 0.7474 & 0.7629 & 0.8611 & \textbf{0.8901} & \(+2.90\) & \(+3.37\)\\

Email-D & 0.4242 & 0.7766 & 0.7559 & 0.7365 & 0.7876 & 0.7773 & 0.7848 & 0.7527 & 0.6233 & \textbf{0.8160} & \(+19.27\) & \(+30.9\)\\

Figeys & 0.3373 & 0.4263  & 0.5013 & 0.4827 &  0.4636 & 0.4274 & 0.5316 & 0.3625 & 0.5506 & \textbf{0.6046} & \(+5.40\) & \(+9.81\)\\

Hamster & 0.3671 & 0.6321  & 0.6321 & 0.4978 &  0.6673 & 0.7695 & 0.5879 & 0.6465 & 0.7729 & \textbf{0.7782} & \(+0.53\) & \(+0.69\)\\

Vidal & 0.4181 & 0.5030 & 0.6444 & 0.5551 & 0.5336 & 0.6561 & 0.7742 & 0.7078 & 0.7324 & \textbf{0.8021} & \(+6.97\) & \(+9.52\)\\

Citeseer & 0.0884 & 0.3709 & 0.5924 & 0.5690 & 0.4487 & 0.5102 & \textbf{0.7302} & 0.6099 & 0.6520 & 0.6956 & \(+4.36\) & \(+6.69\)\\

EPA	& 0.4933 &  0.5644 & 0.5038 & 0.3655  &  0.5991 & 0.5071 & 0.6251 & 0.5795 & 0.7026 & \textbf{0.7549} & \(+5.23\) & \(+7.44\)\\

PowerG & 0.0886 & 0.1804 & 0.1264 & 0.2109 & 0.2109 & 0.2918 & 0.2869 & 0.2476 & 0.2776 & \textbf{0.3001} & \(+2.25\) & \(+8.11\)\\

Router & 0.3979 & 0.4380  & 0.5438 & 0.5263 & 0.4678 & 0.6827 & \textbf{0.7524} & 0.6821 & 0.6677 & 0.7023 & \(+3.46\) & \(+5.18\)\\

Erdos & 0.4079 & 0.5863 & 0.6195 & 0.5797 & 0.6054 & \textbf{0.7683} & 0.7384 & 0.6403 & 0.7538 & 0.7371 & \(-1.67\) & \(-2.22\)\\

Sex & 0.4785 & 0.5177 & 0.6992 & 0.3578 & 0.5596 & 0.5441 & 0.5866 & 0.3052 & 0.7690 & \textbf{0.8207} & \(+5.17\) & \(+6.72\)\\

Twitter & 0.3326 & 0.4553 & 0.3059 & 0.2590 & 0.4604 & 0.2921 & 0.4186 & 0.1832 & 0.5115 & \textbf{0.5635} & \(+5.20\) & \(+10.2\)\\

\bottomrule
\end{tabularx}
}
\caption{Average Jaccard Similarity values of CROWN and competing methods across 15 real-world networks. The columns \(\Delta JS\) and \(I_{\mathrm{rel}}\) represent the absolute and relative improvements of CROWN over 1D-CGS, respectively.}
\label{table:Jacc}
\end{table}

\begin{figure}[H]
    \centering
    \begin{tikzpicture}
        \node (img1) at (0, 0) {\includegraphics[width=0.95 \textwidth]{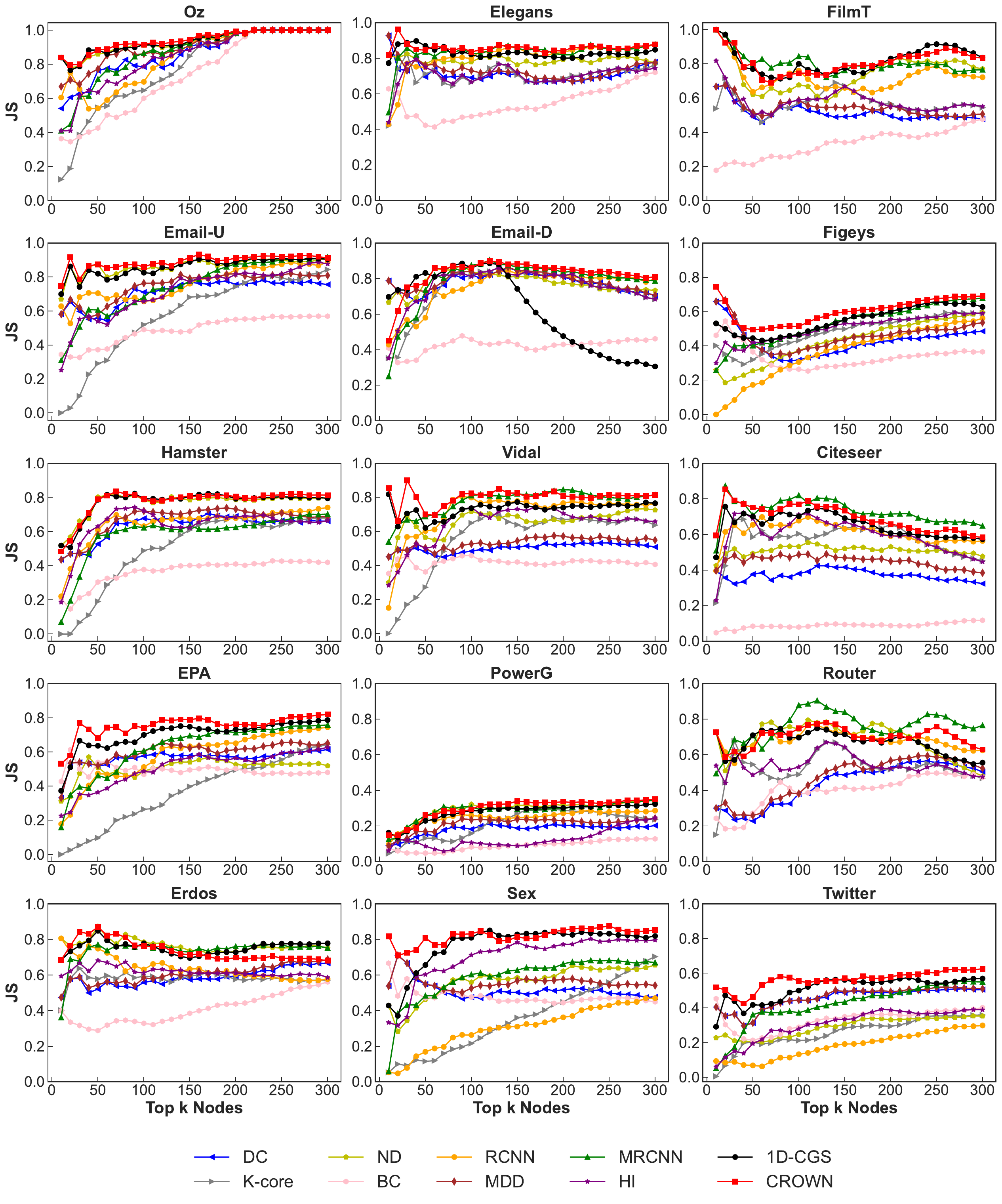}};
    \end{tikzpicture}
    \caption{Jaccard Similarity across different top-\(k\) node selections.}
\label{img:jacc}
\end{figure}

\textbf{Identification of top-ranked influential nodes.} Identifying a set of highly influential nodes is essential in many network applications, where the selection of a limited number of nodes can significantly affect the spreading process. To evaluate the effectiveness of CROWN in this regard, JS is employed to measure the overlap between the top-\(k\) nodes identified by each method and those obtained from SIR simulations.
Fig. \ref{img:jacc} shows how JS changes as the number of selected nodes increases. The results reveal different performance patterns across the evaluated networks. In several networks, including Email-D, Figeys, EPA, and Twitter, CROWN maintains higher JS values than 1D-CGS across many top-\(k\) selections. These differences indicate that CROWN provides a more accurate selection of highly influential nodes under different selection sizes.
A quantitative summary of these results is provided in Table \ref{table:Jacc}. With an average JS of 0.7386, CROWN surpasses 1D-CGS, the second-best performing model, by 4.14, representing a relative improvement of 6.66\%. CROWN also achieves higher overall average JS than MRCNN, ND, and RCNN, which obtain values of 0.6715, 0.6372, and 0.5904, respectively.
Among the evaluated networks, Email-D presents a particularly interesting case. The average JS of 1D-CGS is 0.6233, whereas CROWN achieves 0.8160, resulting in a relative improvement of 30.9\%. This substantial difference is also reflected in Fig. \ref{img:jacc}, where the performance of 1D-CGS decreases as the number of selected nodes increases beyond a certain point, while CROWN maintains comparatively high JS values. Similarly, substantial relative improvements of 10.2\%, 9.81\%, and 9.52\% are observed in Twitter, Figeys, and Vidal, where the average JS increases from 0.5115, 0.5635, and 0.5506 to 0.6046, and 0.7374 to 0.8021, respectively. Additional relative improvements of 8.11\%, 7.44\%, 6.72\%, 6.69\%, and 5.18\% are achieved in PowerG, EPA, Sex, Citeseer, and Router, respectively.

Across the 15 real-world networks, CROWN achieves the highest average JS in 11 networks and outperforms 1D-CGS in 13 networks. In FilmT and Erdos, CROWN achieves slightly lower JS values of 0.8122 and 0.7371, compared with 0.8189 and 0.7538 obtained by 1D-CGS, corresponding to relative reductions of 0.82\% and 2.22\%, respectively. Despite these minor reductions, CROWN maintains competitive performance in both networks. These findings complement the results obtained using Kendall’s Tau, demonstrating that the advantages of diffusion-aware representation learning extend beyond improving overall ranking accuracy to identifying nodes with the greatest spreading influence. The integration of structural characteristics and learned diffusion information enables CROWN to obtain more informative node representations, thereby improving its ability to distinguish highly influential nodes across diverse network topologies.

\begin{figure}[H]
    \centering
    \begin{tikzpicture}
        \node (img1) at (0, 0) {\includegraphics[width=0.95 \textwidth]{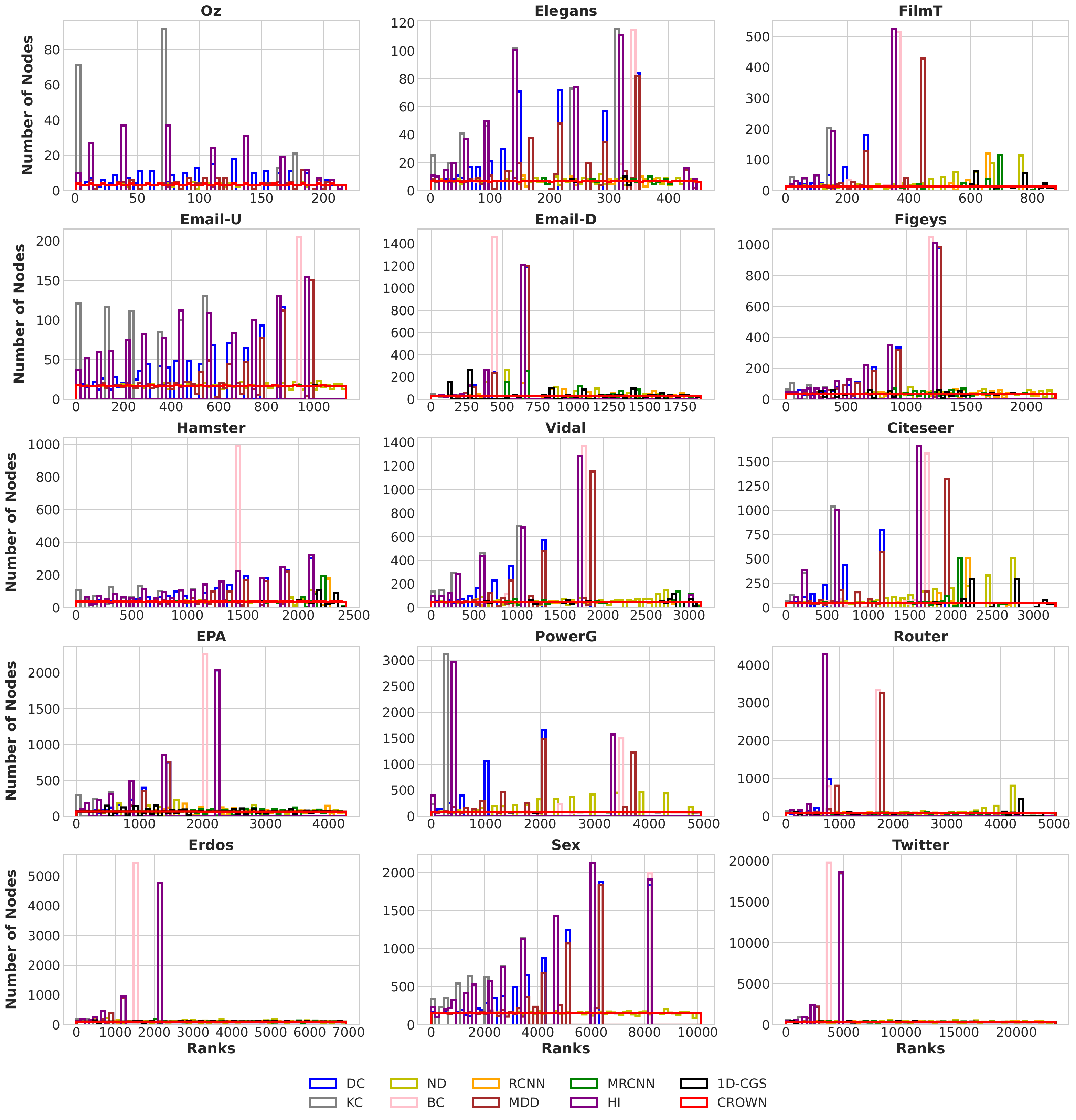}};
    \end{tikzpicture}
    \caption{Distribution of node ranks across 15 real-world networks.}
\label{img:Ranking-Distribution}
\end{figure}

\newcolumntype{R}{>{\centering\arraybackslash}X}
\begin{table}[H] 
\centering
\resizebox{\textwidth}{!}{%
\fontsize{7pt}{8pt}\selectfont
\begin{tabularx}{\textwidth}{lCCCCCCCCCC}
\toprule
\textbf{Net.} & \textbf{BC}	& \textbf{DC} & \textbf{HI} & \textbf{KC} & \textbf{MDD} & \textbf{ND} & \textbf{MRCNN} & \textbf{RCNN} & \textbf{\mbox{1D-CGS}} & \textbf{\mbox{CROWN}}\\
\midrule
Oz & \textbf{1.0} & 0.9227 & 0.7793 & 0.4919 & 0.9810 & 0.9966 & \textbf{1.0} & \textbf{1.0} & \textbf{1.0} & \textbf{1.0}\\
Elegans & 0.8740 & 0.7921 & 0.7079 & 0.6961 & 0.8755 & 0.9936 & 0.9983 & 0.9975 & 0.9996 & \textbf{1.0} \\
FilmT & 0.4255 & 0.4942 & 0.3397 & 0.3324 & 0.5383 & 0.9086 & 0.9610 & 0.9610 & 0.9802 & \textbf{1.0}\\

Email-U & 0.9400 & 0.8873 & 0.8349 & 0.8088 & 0.9227 & 0.9940 & 0.9998 & 0.9998 & 0.9999 & \textbf{1.0} \\
Email-D & 0.1697 & 0.3362 & 0.3199 & 0.3196 & 0.3406 & 0.9330 & 0.9357 & 0.9357 & 0.9363 & \textbf{1.0} \\



Figeys  & 0.6233 & 0.5927 & 0.5648 & 0.5617 & 0.6058 & 0.9887 & 0.9938 & 0.9938 & 0.9938 & \textbf{1.0} \\

Hamster	& 0.7123 & 0.8979  & 0.8771 & 0.8714 & 0.9268 & 0.9823 & 0.9856 & 0.9856 & 0.9937 & \textbf{1.0}\\

Vidal  & 0.6656 & 0.6507 & 0.5649 & 0.5569 & 0.6919 & 0.9712 & 0.9923 & 0.9923 & 0.9945 & \textbf{1.0}\\

Citeseer 	& 0.5910 & 0.5631 & 0.4013 & 0.3911 & 0.6326 & 0.8908 & 0.9495 & 0.9495 & 0.9732 & \textbf{1.0}\\


EPA	& 0.5344 & 0.5285 & 0.4999 & 0.4940 & 0.5393 & 0.9786 & 0.9896 & 0.9896 & 0.9895 & \textbf{1.0}\\

PowerG & 0.8320 & 0.5926 & 0.2831 & 0.2459 & 0.6889 & 0.8866 & 0.9999 & 0.9999 & 0.9995 & \textbf{1.0} \\

Router	& 0.3043 & 0.2886 & 0.0695 & 0.0691 & 0.3030 & 0.9199 & 0.9968 & 0.9965 & 0.9807 & \textbf{1.0} \\


Erdos & 0.1619 & 0.2538 & 0.2481 & 0.2478 & 0.2543 & 0.9831 & 0.9952 & 0.9952 & 0.9951 & \textbf{1.0}\\



Sex & 0.9336 & 0.8057 & 0.7599 & 0.7530 & 0.8419 & 0.9937 & 0.9999 & 0.9999 & 0.9999 & \textbf{1.0}\\

Twitter & 0.0861 & 0.1314 & 0.1224 & 0.1223 & 0.1316 & 0.9869 & 0.9964 & 0.9964 & 0.9964 & \textbf{1.0} \\
\bottomrule
\end{tabularx}
}
\caption{Monotonicity Index values of CROWN and competing methods across 15 real-world networks.}
\label{table:mr}
\end{table}
\textbf{The uniqueness score of ranking.} Nodes with similar structural characteristics do not necessarily have the same spreading influence. However, several influential node identification methods assign identical scores to such nodes, making it difficult to distinguish their relative importance. To examine the ability of CROWN to overcome this limitation, the distribution of node ranks and the corresponding MI values are analyzed.
Fig. \ref{img:Ranking-Distribution} illustrates the distribution of node ranks generated by the evaluated methods across the 15 real-world networks. Several centrality-based methods assign identical ranks to a considerable number of nodes, particularly in networks such as Email-D, Figeys, Router, Erdos, and Twitter. This behavior is mainly associated with their reliance on predefined structural measures, which may produce identical scores for nodes with similar topological characteristics. In contrast, deep learning-based methods generally exhibit greater ranking discriminability due to their ability to learn more detailed node representations.
The numerical results presented in Table \ref{table:mr} highlight the effectiveness of CROWN in distinguishing individual nodes. Remarkably, CROWN achieves a perfect MI score of 1.0 across all 15 real-world networks, regardless of their sizes, connectivity patterns, and structural characteristics. These results demonstrate the ability of CROWN to assign distinct influence scores to individual nodes. In comparison, 1D-CGS, MRCNN, and RCNN achieve overall average MI values of 0.9888, 0.9863, and 0.9862, respectively. The consistently high MI values obtained by CROWN demonstrate its superior ability to generate distinguishable influence scores across diverse network topologies.
The exceptional ranking discriminability of CROWN may be attributed to the integration of its structural and diffusion-aware learning mechanisms. While ABC and CDC characterize the distribution of branching opportunities and the relationships between successive propagation scales, the competitive overlap-controlled diffusion mechanism captures differences in potential spreading behavior. Furthermore, adaptive multi-wave representation learning enables the model to consider the relative importance of different diffusion stages when constructing node representations. The integration of these mechanisms provides a richer representation of individual node characteristics, reducing the occurrence of identical influence scores.

\subsection{Ablation Study}\label{sec:Ablation Study}
\begin{figure}[H]
    \centering
    \begin{tikzpicture}
        \node (img1) at (0, 0) {\includegraphics[width=0.95 \textwidth]{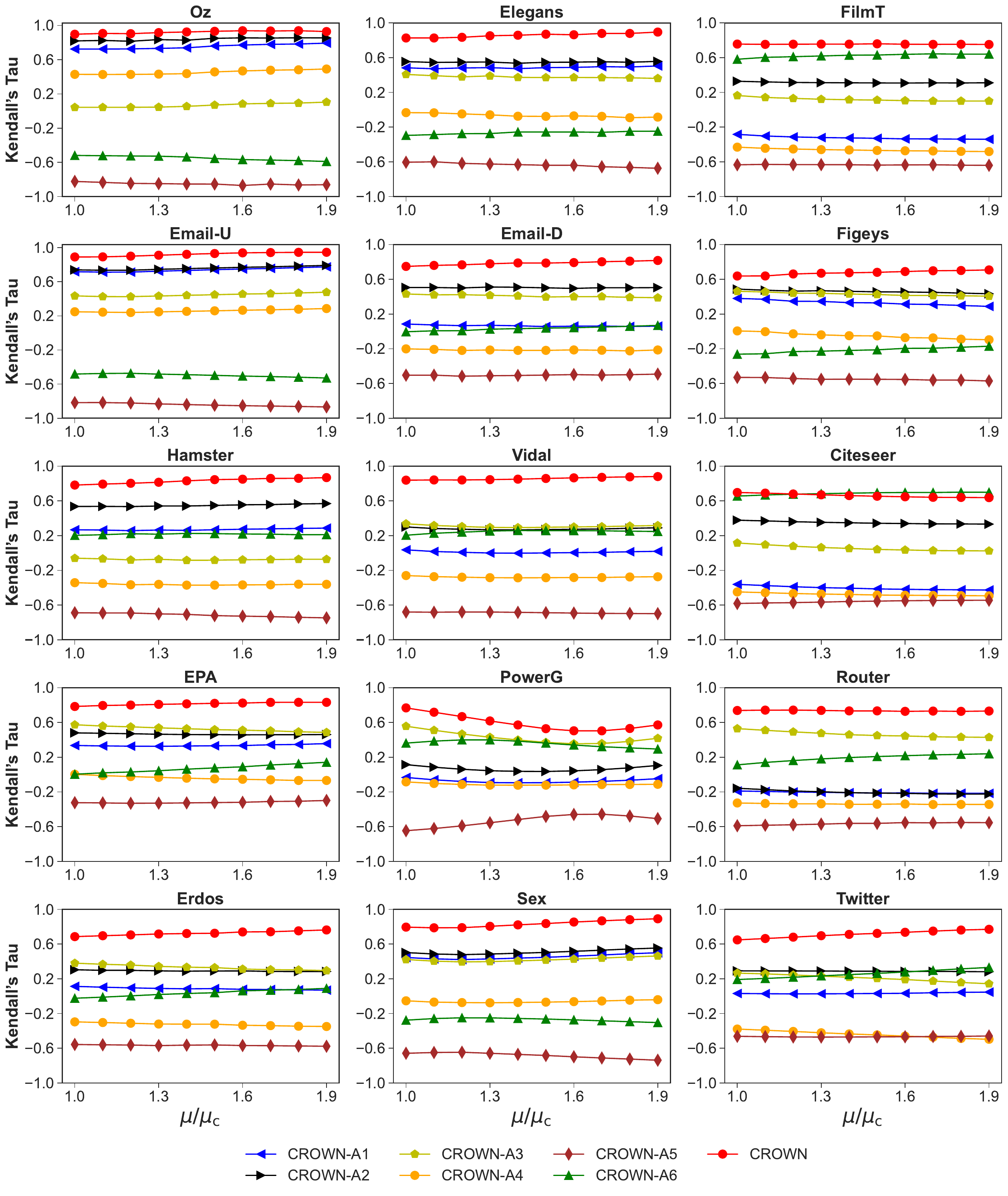}};
    \end{tikzpicture}
    \caption{Effect of individual CROWN components on ranking accuracy.}
\label{img:AblationStudy}
\end{figure}

To investigate the contribution of individual components within CROWN, a comprehensive ablation study is conducted across the 15 real-world networks. Since the proposed framework integrates multiple structural features and diffusion-aware learning mechanisms, examining their individual contributions provides a better understanding of their importance in estimating node spreading influence.
For this purpose, six modified variants of CROWN are constructed by selectively removing specific components while retaining the remaining parts of the framework. Each variant is independently trained using the same training network, loss function, and hyperparameter settings as the complete CROWN model. This ensures a consistent comparison of the contributions of individual components. As summarized in Table \ref{tab:ablations}, CROWN-A1 and CROWN-A2 exclude ABC and CDC, respectively, whereas CROWN-A3 excludes both features to investigate their combined contribution. CROWN-A4 removes the competitive exposure gate to examine the importance of adaptive exposure during diffusion learning. CROWN-A5 excludes the wave attention mechanism, while CROWN-A6 removes the adaptive structural-diffusion fusion mechanism. The complete CROWN architecture serves as the reference model for evaluating the effectiveness of these components.
\begin{table}[htbp]
\centering
\fontsize{8pt}{9pt}\selectfont
\begin{tabular}{lccccc}
\toprule
Model & ABC & CDC & adaptive exposure gate & Wave attention & Adaptive fusion \\
\midrule
CROWN-A1 & $\times$ & $\checkmark$ & $\checkmark$ & $\checkmark$ & $\checkmark$ \\
CROWN-A2 & $\checkmark$ & $\times$ & $\checkmark$ & $\checkmark$ & $\checkmark$ \\
CROWN-A3 & $\times$ & $\times$ & $\checkmark$ & $\checkmark$ & $\checkmark$ \\
CROWN-A4 & $\checkmark$ & $\checkmark$ & $\times$ & $\checkmark$ & $\checkmark$ \\
CROWN-A5 & $\checkmark$ & $\checkmark$ & $\checkmark$ & $\times$ & $\checkmark$ \\
CROWN-A6 & $\checkmark$ & $\checkmark$ & $\checkmark$ & $\checkmark$ & $\times$ \\
CROWN & $\checkmark$ & $\checkmark$ & $\checkmark$ & $\checkmark$ & $\checkmark$ \\
\hline
\end{tabular}
\caption{Structural and architectural configurations of CROWN and its ablation variants.}
\label{tab:ablations}
\end{table}
Fig. \ref{img:AblationStudy} illustrates the Kendall’s Tau results obtained by CROWN and its six modified variants under varying infection rates. The experimental results reveal considerable differences in ranking performance among the evaluated variants. Although the extent of performance reduction varies depending on the removed component and network topology, the complete CROWN architecture consistently demonstrates strong overall ranking performance.
The results of CROWN-A1 and CROWN-A2 demonstrate the importance of the proposed structural features, ABC and CDC, respectively. Removing ABC reduces the available information about the number and distribution of branching opportunities among neighboring nodes, whereas excluding CDC limits the information about the ability of these branches to continue spreading across successive network neighborhoods. The differences in ranking performance between these two variants indicate that the importance of each feature varies across networks with different structural characteristics. Furthermore, the performance of CROWN-A3 demonstrates the importance of incorporating both features alongside node degree and AND. Although these two conventional features provide useful information about local connectivity, ABC and CDC provide additional information about potential spreading behavior beyond immediate neighbors. The results also suggest that these features complement each other and contribute to the overall ranking performance of CROWN.

A considerable reduction in ranking accuracy is observed in CROWN-A4 when the adaptive exposure gate is removed. Within the competitive overlap-controlled diffusion mechanism, this gate enables CROWN to balance overlap-controlled exposure and cumulative exposure according to the structural characteristics and diffusion states of individual nodes. Since nodes may receive multiple spreading contributions from their neighbors, balancing these two types of exposure is important for learning potential spreading behavior. Removing the adaptive exposure gate limits the ability of the model to adjust these contributions according to different network structures and diffusion states, which may explain the lower ranking accuracy observed in CROWN-A4. Among the evaluated variants, CROWN-A5 shows the largest overall reduction in ranking accuracy, producing negative Kendall’s Tau values across many of the evaluated networks. These negative values indicate that the predicted rankings tend to follow an opposite order to the ground-truth rankings. This observation highlights the importance of the wave attention mechanism in determining the contribution of individual diffusion waves. Since different waves provide different information about potential spreading behavior, assigning suitable importance to each wave is essential for learning effective node representations. Removing this mechanism limits the ability of the model to identify the most informative diffusion waves. The considerable difference in ranking performance between CROWN and CROWN-A5 demonstrates the importance of wave attention within the adaptive wave representation mechanism.

The results obtained by CROWN-A6 demonstrate the importance of adaptive structural-diffusion fusion. Structural and diffusion representations provide different but complementary information about node influence. However, the importance of these representations may vary from one node to another. The adaptive structural-diffusion fusion mechanism enables CROWN to learn how much each representation contributes to the final node representation. As shown in Fig. \ref{img:AblationStudy}, removing this mechanism reduces ranking accuracy across several networks. These results indicate that adaptively combining structural and diffusion information is important for learning effective node representations and accurately estimating the spreading influence of individual nodes.

\begin{figure}[H]
    \centering
    \begin{tikzpicture}
        \node (img1) at (0, 0) {\includegraphics[width=0.95 \textwidth]{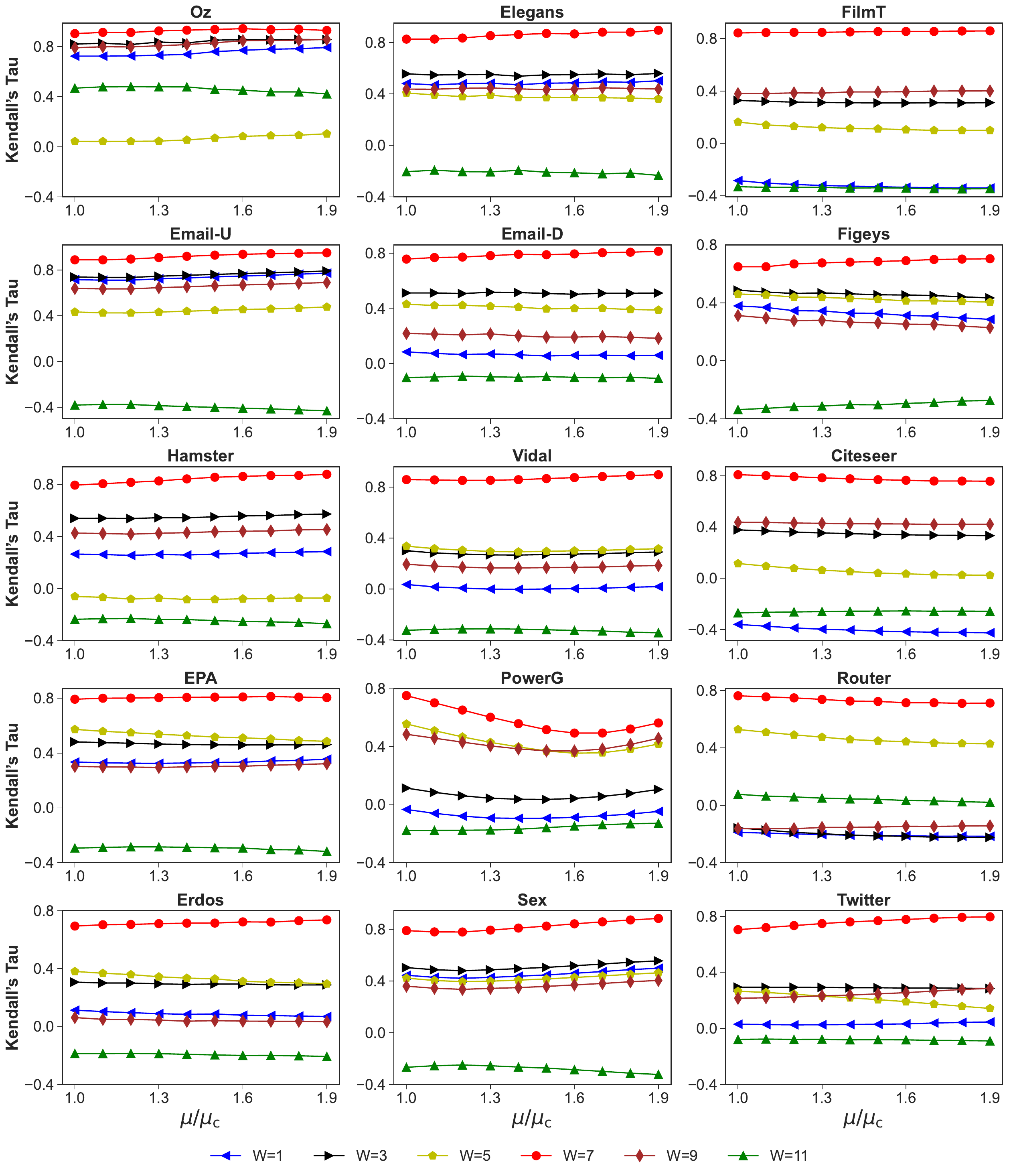}};
    \end{tikzpicture}
    \caption{Effect of the number of diffusion waves on ranking accuracy.}
\label{img:WaveStudy}
\end{figure}

\subsection{Parameter Sensitivity Analysis}\label{sec:Parameter Sensitivity Analysis}
The number of diffusion waves is an important parameter in CROWN, as it determines the number of successive propagation stages considered during diffusion representation learning. Using a small number of waves may limit the ability of the model to capture spreading information beyond immediate neighborhoods, whereas using too many waves may introduce less useful information and increase computational costs. Therefore, selecting an appropriate number of diffusion waves is important for maintaining high ranking accuracy.
To investigate the effect of this parameter, six different wave configurations are considered, corresponding to \(W \in \{1,3,5,7,9,11\}\), where \(W\) denotes the number of diffusion waves. The performance of each configuration is evaluated across the 15 real-world networks using Kendall’s Tau under varying infection rates. The corresponding experimental results are presented in Fig. \ref{img:WaveStudy}. The results show that the ranking performance of CROWN is considerably affected by the number of diffusion waves. Configurations with one or three waves generally achieve lower ranking accuracy, indicating that learning from a limited number of propagation stages may not provide sufficient information about node spreading capabilities. Increasing the number of waves to five improves ranking accuracy in several networks, although the extent of improvement varies depending on network topology.

Among the evaluated configurations, CROWN achieves the strongest overall ranking performance when seven diffusion waves are employed. As illustrated in Fig. \ref{img:WaveStudy}, this configuration maintains high Kendall’s Tau values across networks with different structural characteristics and infection rates. Particularly noticeable differences between seven waves and the other configurations are observed in networks such as FilmT, Email-D, Hamster, EPA, and Erdos. However, further increasing the number of diffusion waves to nine or eleven does not lead to additional improvements. Instead, a considerable reduction in ranking accuracy is observed across several networks, particularly when eleven waves are employed. This suggests that information obtained from later diffusion waves does not necessarily improve the estimation of node influence. As the diffusion process continues, the additional spreading information may become less useful for distinguishing individual nodes, potentially reducing the effectiveness of the learned diffusion representations.

These observations indicate that increasing the number of diffusion waves does not necessarily improve ranking performance. Accordingly, seven diffusion waves are selected as the default configuration of CROWN, as this setting provides the strongest and most consistent ranking performance across the evaluated configurations.

\subsection{Computational Efficiency}\label{sec:RT}
\begin{figure}[H]
    \centering
    \begin{tikzpicture}
        \node (img1) at (0, 0) {\includegraphics[width=0.95 \textwidth]{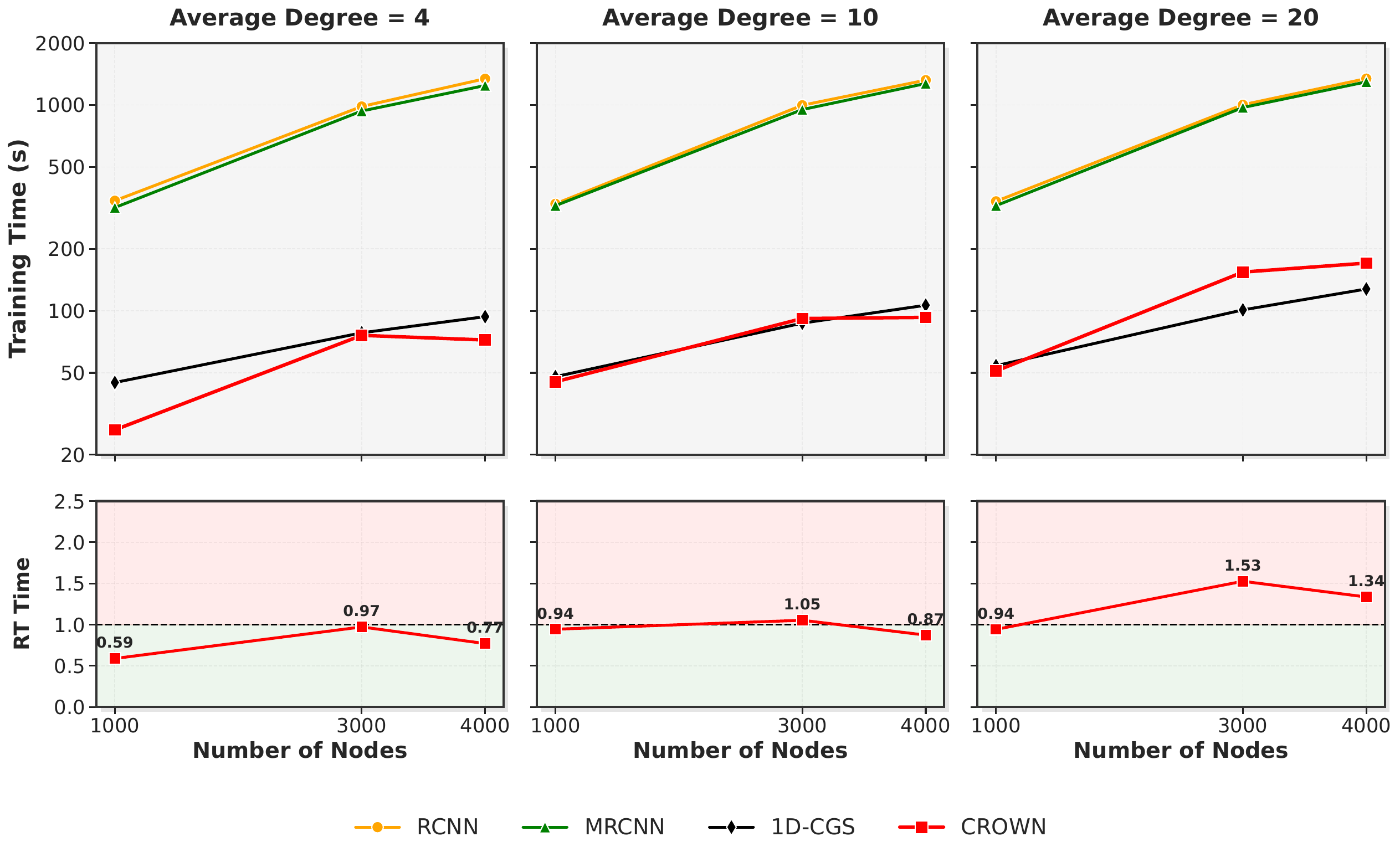}};
    \end{tikzpicture}
    \caption{Training time comparison of CROWN and existing deep learning-based methods under different network configurations.}
\label{img:trainingTime}
\end{figure}

The proposed CROWN framework introduces several learning mechanisms to capture structural characteristics and diffusion behavior while maintaining a lightweight architecture. To examine the computational cost of these mechanisms, the efficiency of CROWN is evaluated in terms of both training and testing times. The training time analysis investigates the effect of network size and average degree, while the testing time analysis evaluates the computational performance of CROWN on 15 real-world networks. The corresponding results are presented in Fig. \ref{img:trainingTime} and Table \ref{table:runTime}, respectively.
\textbf{Training efficiency.} To investigate the effect of network size and connectivity on training time, CROWN is compared with deep learning-based methods, using BA networks with 1000, 3000, and 4000 nodes and average degrees of 4, 10, and 20. The corresponding results are presented in Fig. \ref{img:trainingTime}. The experimental results show that CROWN requires considerably less training time than RCNN and MRCNN across all evaluated network configurations. As the number of nodes increases, the training time of RCNN and MRCNN increases substantially, whereas CROWN and 1D-CGS maintain considerably lower computational costs. Compared with 1D-CGS, CROWN achieves shorter training times in six of the nine evaluated configurations. To further investigate the difference between CROWN and 1D-CGS, their relative training times are presented in the lower panels of Fig. \ref{img:trainingTime}. A value below one indicates that CROWN requires less training time than 1D-CGS, whereas a value above one indicates additional training time. For networks with an average degree of 4, CROWN consistently achieves shorter training times, with reductions ranging from 3\% to 41\%. However, for networks with higher average degrees, CROWN requires additional training time in some configurations. This increase attributed to the adaptive diffusion mechanism, which processes spreading information across network connections over multiple diffusion waves. Despite these additional operations, CROWN maintains competitive training efficiency compared with 1D-CGS.
\textbf{Testing efficiency.} The testing times of CROWN and the nine competing methods across the 15 real-world networks are presented in Table \ref{table:runTime}. The results demonstrate that CROWN requires considerably less testing time than RCNN and MRCNN across all evaluated networks. The average testing times of CROWN, RCNN, and MRCNN are 0.1309, 19.6202, and 20.9175 seconds, respectively. These results highlight the computational efficiency of CROWN despite incorporating additional structural features and adaptive diffusion learning mechanisms.
The computational advantage of CROWN is particularly noticeable in large-scale networks. For example, on large network like Twitter, CROWN requires only 0.5848 seconds, whereas RCNN and MRCNN require 59.8849 and 66.3970 seconds, respectively. Furthermore, CROWN completes influence prediction in less than one second across all evaluated real-world networks.
Compared with 1D-CGS, CROWN requires slightly more testing time on average, with an average difference of approximately 0.0632 seconds. However, CROWN achieves shorter testing times on the CiteSeer and Sex networks. The small increase in average testing time is accompanied by improvements in overall ranking accuracy and the identification of highly influential nodes. Although several traditional centrality-based methods require less computational time, they generally achieve lower ranking accuracy than CROWN.
Overall, the experimental results demonstrate that CROWN maintains competitive computational efficiency during both training and testing while achieving higher overall ranking accuracy than the competing methods. These findings indicate that incorporating additional structural features and adaptive diffusion learning mechanisms can improve influential node identification while maintaining relatively low computational costs. Furthermore, the experimental findings address the research question by demonstrating that integrating diffusion-aware structural features with adaptive diffusion learning can improve influential node identification across diverse network topologies. Specifically, ABC and CDC capture branching opportunities and spreading potential across different network scales, while competitive overlap-controlled diffusion and adaptive wave representation learning enable CROWN to capture potential spreading behavior across successive propagation stages. The improved ranking accuracy observed across most real-world networks, despite training on a single synthetic network, highlights the effectiveness and generalization capability of the proposed framework. Together with the computational efficiency results, these findings demonstrate that diffusion-aware representation learning provides an effective balance between ranking accuracy, generalization capability, and computational efficiency.

\newcolumntype{K}{>{\centering\arraybackslash}X}
\begin{table}[H] 
\centering
\resizebox{\textwidth}{!}{%
\fontsize{8pt}{9pt}\selectfont
\begin{tabularx}{\textwidth}{lCCCCCCCCCC}
\toprule
\textbf{Net.} & \textbf{BC}	& \textbf{DC} & \textbf{HI} & \textbf{KC} &  
 \textbf{MDD} & \textbf{ND} & \textbf{MRCNN} & \textbf{RCNN} &  
 \textbf{\mbox{1D-CGS}} & \textbf{CROWN}\\
\midrule

Oz & 0.3146 & 0.0010 & 0.0060 & 0.0030 & 0.0121 & 0.0121 & 0.6561 & 0.6133 & 0.0040 & 0.0172\\

Elegans & 1.7411 & 0.0131 & 0.0021 & 0.0044 & 0.0308 & 0.0005 & 4.1688 & 3.8492 & 0.0021 & 0.0110\\

FilmT & 2.6762 & 0.0002 & 0.0100 & 0.0021 & 0.0546 & 0.0007 & 2.8844 & 1.4136 & 0.0011 & 0.0217\\

Email-U & 7.8906 & 0.0074 & 0.0110 & 0.0020 & 0.0815 & 0.0065 & 4.6982 & 2.9429 & 0.0011 & 0.0131 \\

Email-D & 18.3628 & 0.0125 & 0.0130 & 0.0032 & 0.0607 & 0.0158 & 13.7373 & 13.3983 & 0.0167 & 0.0206 \\

Figeys  & 30.4600 & 0.0015 & 0.0177 & 0.0144 & 0.0785 & 0.0010 & 14.7221 & 14.4943 & 0.0200 & 0.0413 \\

Hamster	& 40.7896 & 0.0080 & 0.0286 & 0.0271 & 0.2944 & 0.0031 & 33.4616 & 32.3385 & 0.0373 & 0.0904 \\

Vidal & 42.8357 & 0.0017 & 0.0141 & 0.0132 & 0.1096 & 0.0111 & 9.9423 & 8.1376 & 0.0548 & 0.4472\\

Citeseer & 62.7603 & 0.0097 & 0.0287 & 0.0319 & 0.2909 & 0.0241 & 6.2092 & 5.0508 & 0.0792 & 0.0467\\

EPA	& 101.3298 & 0.0126 & 0.0149 & 0.0171 & 0.1284 & 0.0161 & 16.2612 & 14.4359 & 0.0276 & 0.0527\\

PowerG & 118.6434 & 0.0069 & 0.0158 & 0.0316 & 0.1184 & 0.0036 & 8.7750 & 12.7999 & 0.0323 & 0.0620\\

Router & 118.9073 & 0.0189 & 0.0280 & 0.0167 & 0.1050 & 0.0098 & 14.0847 & 12.2271 & 0.0323 & 0.0500\\

Erdos & 249.3875 & 0.0114 & 0.0356 & 0.0411 & 0.1772 & 0.0215 & 42.1965 & 40.9945 & 0.0479 & 0.0895\\

Sex & 881.2367 & 0.0177 & 0.1207 & 0.1196 & 0.6440 & 0.0203 & 75.5687 & 71.7222 & 0.4552 & 0.4155\\

Twitter & 2960.6545 & 0.0026 & 0.1497 & 0.1247 & 0.5546 & 0.0319 & 66.3970 & 59.8849 & 0.2045 & 0.5848\\

\bottomrule
\end{tabularx}
}
\caption{Testing time comparison (in seconds) of CROWN and competing methods across all real-world networks.}
\label{table:runTime}
\end{table}

\section{Conclusion} \label{sec:conclusion}
This study introduced CROWN, an advanced diffusion-aware deep learning framework for identifying influential nodes in complex networks. The proposed framework addresses the limitations of existing learning-based methods by considering both network structural characteristics and potential spreading behavior. Two novel structural features, ABC and CDC, were developed to capture branching opportunities and spreading capabilities across different network scales. Furthermore, the competitive overlap-controlled diffusion mechanism enables CROWN to learn potential spreading behavior while reducing repeated node activation. The integration of adaptive multi-wave representation learning and structural-diffusion fusion allows the framework to capture informative diffusion patterns and combine them with structural information for accurate influence prediction.

The experimental evaluation was conducted across 15 real-world networks with different sizes and topological characteristics. CROWN achieved the highest average Kendall’s Tau and Jaccard Similarity of 0.7955\% and 0.7386\%, respectively, with average absolute improvements of 4.24\% and 4.14\% over the second-best-performing deep learning model. Furthermore, CROWN achieved a perfect MI of 1.0 across all evaluated networks. The ablation study demonstrated the contribution of the proposed structural features and adaptive learning mechanisms, while the parameter sensitivity analysis confirmed the effectiveness of using seven diffusion waves. Despite incorporating additional learning mechanisms, CROWN maintained competitive computational efficiency during both training and testing. Its improved performance across diverse real-world networks, despite being trained on a synthetic network, also highlights its generalization capability.
Overall, the findings demonstrate that incorporating diffusion-aware representation learning into influential node identification provides an effective balance between ranking accuracy, generalization capability, and computational efficiency. However, the current framework focuses on undirected and unweighted networks, with spreading influence estimated using the SIR model. Future research will focus on extending CROWN to directed, weighted, and dynamic networks, investigating its performance under different diffusion models, and developing adaptive strategies for determining the number of diffusion waves according to network characteristics.

\section*{Declarations} 

\section*{Funding} 
No funding was received for conducting this research.

\section*{Conflict of interest/Competing interests} 
The authors declare that there is no conflict of interest. The authors declare that they have no known competing financial interests or personal relationships that could have appeared to influence the work reported in this paper.

\section*{Data availability} 
All data used in this study are available from public repositories.

\section*{Author Contribution}
Mohammed A. Ramadhan and Abdulhakeem O. Mohammed made the primary contributions to this research, including conceptualization, methodological design, development and implementation of the proposed framework, experimental design, performance evaluation, interpretation of results, manuscript writing, and revision. Shamal AL-Dohuki contributed to experimental design, performance evaluation, interpretation of results, manuscript writing, and revision. All authors read and approved the final manuscript.

\bibliographystyle{elsarticle-num} 
\bibliography{sample}

\end{document}